\documentclass[11pt]{article}
\usepackage[T1]{fontenc}
\usepackage{lmodern}
\usepackage[utf8]{inputenc}
\usepackage[a4paper,margin=27mm]{geometry}
\usepackage{amsmath,amssymb,amsthm,mathtools,booktabs,microtype,xcolor}
\usepackage{aliascnt}
\usepackage{setspace}
\usepackage{xr-hyper}
\usepackage[hidelinks]{hyperref}
\usepackage[capitalize,noabbrev]{cleveref}
\newcommand{\dataavailability}{The Lean library that supports the findings of this study is provided as an ancillary file of the arXiv version of this paper (\texttt{lean.zip}).}
\newcommand{\leansupplement}{ The Lean library, with instructions for its use, is provided as a separate archive.}
\ifdefined\journalstyle
  \newtheoremstyle{jplain}{}{}{\itshape}{}{\bfseries}{.}{ }{\thmname{#1}\thmnumber{ #2}}
  \newtheoremstyle{jdefinition}{}{}{\normalfont}{}{\bfseries}{.}{ }{\thmname{#1}\thmnumber{ #2}}
  \newtheoremstyle{jremark}{}{}{\normalfont}{}{\itshape}{.}{ }{\thmname{#1}\thmnumber{ #2}}
  \theoremstyle{jplain}
  \newtheorem{theorem}{Theorem}
\else
  \numberwithin{equation}{section}
  \newtheorem{theorem}{Theorem}[section]
\fi
\newaliascnt{lemma}{theorem}
\newtheorem{lemma}[lemma]{Lemma}
\aliascntresetthe{lemma}
\newaliascnt{proposition}{theorem}
\newtheorem{proposition}[proposition]{Proposition}
\aliascntresetthe{proposition}
\ifdefined\journalstyle\theoremstyle{jdefinition}\else\theoremstyle{definition}\fi
\newaliascnt{definition}{theorem}
\newtheorem{definition}[definition]{Definition}
\aliascntresetthe{definition}
\ifdefined\journalstyle\theoremstyle{jremark}\else\theoremstyle{remark}\fi
\newaliascnt{remark}{theorem}
\newtheorem{remark}[remark]{Remark}
\aliascntresetthe{remark}
\providecommand{\SM}{supplementary material}
\providecommand{\refcite}[1]{Ref.~\cite{#1}}
\providecommand{\refscite}[1]{Refs.~\cite{#1}}
\providecommand{\leansupplement}{}
\newcommand{\Nop}{\hat N}
\newcommand{\ev}[1]{\langle #1\rangle}
\newcommand{\abs}[1]{\lvert #1\rvert}
\newcommand{\cT}{\mathcal T}
\newcommand{\cP}{\mathcal P}
\newcommand{\Ttp}{T_2'}
\DeclareMathOperator{\spn}{span}

\newcommand{\pid}[1]{\textup{[\texttt{#1}\csname leanmark@\csname lean@#1\endcsname\endcsname]}}
\expandafter\newcommand\csname leanmark@none\endcsname{\textcolor{red}{; not in Lean}}
\expandafter\newcommand\csname leanmark@part\endcsname{\textcolor{red}{; partly in Lean}}
\expandafter\newcommand\csname leanmark@full\endcsname{}
\expandafter\def\csname lean@A\endcsname{full}
\expandafter\def\csname lean@A1.contraction\endcsname{full}
\expandafter\def\csname lean@A1.degree\endcsname{full}
\expandafter\def\csname lean@A1.eq3\endcsname{full}
\expandafter\def\csname lean@A1.eq6\endcsname{full}
\expandafter\def\csname lean@A1.homog\endcsname{full}
\expandafter\def\csname lean@A1.shift\endcsname{full}
\expandafter\def\csname lean@A2.decomp\endcsname{full}
\expandafter\def\csname lean@A2.kinetic\endcsname{full}
\expandafter\def\csname lean@A2.shell\endcsname{full}
\expandafter\def\csname lean@A3.eq10\endcsname{full}
\expandafter\def\csname lean@A3.eq6use\endcsname{full}
\expandafter\def\csname lean@A3.eq7\endcsname{full}
\expandafter\def\csname lean@A3.split\endcsname{full}
\expandafter\def\csname lean@A3.w31\endcsname{full}
\expandafter\def\csname lean@A4.crossed\endcsname{full}
\expandafter\def\csname lean@A4.direct\endcsname{full}
\expandafter\def\csname lean@A4.main\endcsname{full}
\expandafter\def\csname lean@A4.pairs\endcsname{full}
\expandafter\def\csname lean@A4.sep\endcsname{full}
\expandafter\def\csname lean@A5.coeff\endcsname{full}
\expandafter\def\csname lean@A5.count\endcsname{full}
\expandafter\def\csname lean@A5.lattice\endcsname{full}
\expandafter\def\csname lean@A5.main\endcsname{full}
\expandafter\def\csname lean@A5.pairs\endcsname{full}
\expandafter\def\csname lean@A5.reg\endcsname{full}
\expandafter\def\csname lean@A6.absorb\endcsname{full}
\expandafter\def\csname lean@A6.low\endcsname{full}
\expandafter\def\csname lean@A6.total\endcsname{full}
\expandafter\def\csname lean@A6.uv\endcsname{full}
\expandafter\def\csname lean@A6.uvid\endcsname{full}
\expandafter\def\csname lean@B\endcsname{full}
\expandafter\def\csname lean@B1\endcsname{full}
\expandafter\def\csname lean@B2\endcsname{full}
\expandafter\def\csname lean@B3\endcsname{full}
\expandafter\def\csname lean@B3.local\endcsname{full}
\expandafter\def\csname lean@B4\endcsname{full}
\expandafter\def\csname lean@C\endcsname{full}
\expandafter\def\csname lean@C.T\endcsname{full}
\expandafter\def\csname lean@C.V\endcsname{full}
\expandafter\def\csname lean@C.high\endcsname{full}
\expandafter\def\csname lean@C.low\endcsname{full}
\expandafter\def\csname lean@C.root\endcsname{full}
\expandafter\def\csname lean@C1\endcsname{full}
\expandafter\def\csname lean@C3\endcsname{full}
\expandafter\def\csname lean@C4\endcsname{full}
\expandafter\def\csname lean@C6\endcsname{full}
\expandafter\def\csname lean@F.compact\endcsname{full}
\expandafter\def\csname lean@F.mono\endcsname{full}
\expandafter\def\csname lean@F.state\endcsname{full}
\expandafter\def\csname lean@L.kernel\endcsname{full}
\expandafter\def\csname lean@L.sums\endcsname{full}
\expandafter\def\csname lean@TL.cellbound\endcsname{full}
\expandafter\def\csname lean@TL.compare\endcsname{full}
\expandafter\def\csname lean@TL.cut\endcsname{full}
\expandafter\def\csname lean@TL.glue\endcsname{full}
\expandafter\def\csname lean@TL.hartree\endcsname{full}
\expandafter\def\csname lean@TL.kernel\endcsname{full}
\expandafter\def\csname lean@TL.riemann\endcsname{full}
\expandafter\def\csname lean@TL.sea\endcsname{full}
\expandafter\def\csname lean@TL.yukawa\endcsname{full}
\expandafter\def\csname lean@Thm I\endcsname{full}
\expandafter\def\csname lean@Thm II\endcsname{full}
\expandafter\def\csname lean@Thm III\endcsname{full}
\expandafter\def\csname lean@W.connected\endcsname{full}
\newcommand{\suppdoc}{supplement-labels}
\title{High-Density Asymptotics of the Variational\\
Two-Electron Reduced-Density-Matrix Method\\
with PQG and $T_2'$ Conditions}
\author{Maho Nakata\\
\small RIKEN Cluster for Pioneering Research, Wako, Saitama 351-0198, Japan}
\date{December 26, 2026}
\ifdefined\doublespaced\fi
\begin{document}
\maketitle
\begin{abstract}
The variational two-electron reduced-density-matrix (2-RDM) method minimizes the energy over 2-RDMs that satisfy necessary conditions for $N$-representability and gives a lower bound to the ground-state energy in a given basis.
Its accuracy is known mainly from calculations on finite systems.
We determine its behavior analytically for an extended metallic system for which second-order perturbation theory diverges: the three-dimensional, unpolarized, uniform electron gas, treated in periodic boxes with closed shells and a plane-wave basis.
With the $P$, $Q$, $G$, and $T_2'$ conditions, we prove that at high density the minimum of the energy per electron, relative to the Fermi sea, is $a\ln r_s+O(1)$ with $a=(1-\ln2)/\pi^2$ hartree, the coefficient of Gell-Mann and Brueckner for the exact energy.
The error is bounded uniformly in the number of electrons $N\ge6\pi^2r_s^{-3}$ and in the cutoff of the basis, if the latter is at least three Fermi momenta.
The exact energy of the same finite systems satisfies the same estimate, so that the relative error of the correlation energy vanishes as $r_s\to0$.
In the lower bound, the $G$ condition limits the energy gained from long-wavelength density fluctuations, as screening does, and the $T_2'$ condition leads to the logarithmic coefficient of second-order perturbation theory at larger momentum transfers.
At every fixed density, the minimum per electron converges in the limit of a complete basis followed by that of an infinite system.
The constant term and the coefficient for weaker sets of conditions are not determined here.
The theorems are formalized in the proof assistant Lean~4.
\end{abstract}
\section{Introduction}\label{sec:intro}
The energy of a many-electron system with pair interactions is a linear function of the two-electron reduced density matrix (2-RDM). The variational 2-RDM method minimizes this function over the 2-RDMs that satisfy necessary conditions for $N$-representability, that is, for being derived from a state of $N$ electrons~\cite{Coleman1963,GarrodPercus1964}. To decide
whether a 2-RDM is $N$-representable is computationally difficult in general: the corresponding promise problem is QMA-complete~\cite{LiuChristandlVerstraete2007}. The method therefore uses a subset of the necessary conditions that can be imposed by semidefinite programming, and its minimum is a lower bound to the exact energy in the same basis.
The two-index conditions are known as $P$, $Q$, and $G$~\cite{Coleman1963,GarrodPercus1964}. The three-index conditions $T_1$ and $T_2$ are combinations of positivity conditions for three-particle operators that depend on the 2-RDM alone~\cite{Erdahl1978,Zhao2004}, and the condition $\Ttp$ strengthens $T_2$ by the inclusion of one-index
operators~\cite{Erdahl1978,BraamsPercusZhao2007}. Calculations with various subsets of these conditions are reported in \refscite{Nakata2001,Mazziotti2004,Zhao2004,Nakata2008}, and a review is given in \refcite{Mazziotti2012}. In calculations with
$P$, $Q$, $G$, $T_1$, and $\Ttp$ for 57 states of small atoms and molecules, the method usually gave between 100\% and 101\% of the correlation energy~\cite{Nakata2008}.

General statements about the error of the method are scarcer than numerical comparisons. Hastings showed that the relaxation of degree four, to which the 2-RDM method with two-index conditions corresponds, does not reproduce second-order perturbation theory for fermions with quartic interactions in general, whereas a fragment of the relaxation of degree six
does~\cite{Hastings2022,Hastings2024}. For interactions that conserve the number of electrons, the operators of this fragment are contained in the $\Ttp$ condition, and the method with $P$, $Q$, $G$, and $\Ttp$ is exact through the third order of M{\o}ller--Plesset perturbation theory for a canonical restricted Hartree--Fock reference with a gap in a finite basis, at a fixed number of electrons~\cite{Nakata2026}. These
results for finite systems do not provide error bounds that are uniform as the gap closes. For the uniform electron gas, already the second-order correlation energy per electron diverges in the limit of a large system. Moreover, the error need not be proportional to the size of the system: calculations on noninteracting copies of a molecule
show that the method is not size extensive with the $P$, $Q$, and $G$ conditions~\cite{NakataYasuda2009}. It is therefore not evident what the method gives for the correlation energy per electron of an extended metallic system.

The uniform electron gas at high density is the basic example of a metallic system. The Coulomb interaction is weak there, but perturbation theory fails. For the unpolarized three-dimensional gas, the correlation energy per electron, that is, the energy relative to the Fermi sea, is expected to have the expansion
\begin{equation}\label{eq:gb}
 e_{\mathrm c}(r_s)=a\ln r_s+b+o(1),\qquad a=\frac{1-\ln2}{\pi^2}\approx0.0311,\qquad r_s\to0,
\end{equation}
in hartrees, where $b$ is a constant and $r_s$ is the radius, in units of the Bohr radius, of the ball whose volume is the volume per electron. The logarithm was found by Macke~\cite{Macke1950}, and Gell-Mann and Brueckner obtained the constant by summing the most divergent terms of the perturbation series to all orders and including the second-order exchange energy~\cite{GellMannBrueckner1957}. The energy per electron in second order diverges
logarithmically at small momentum transfers $q$, and screening removes the divergence at $\abs q\approx\sqrt{r_s}$ in units of the Fermi momentum. An approximate method has the correct coefficient $a$ if it reproduces the logarithm of the second-order energy that comes from the transfers between $\sqrt{r_s}$ and one, and if the energy that it gains from smaller and from larger
transfers is $o(\abs{\ln r_s})$. For a relaxation, whose energy lies below the exact one, the second requirement is as important as the first.

In this paper, we prove that the variational 2-RDM method with the $P$, $Q$, $G$, and $\Ttp$ conditions meets both requirements. We consider $N$ electrons in a periodic box with closed shells and a plane-wave basis with the cutoff $\Lambda$ in units of the Fermi momentum. Let $e_{N,\Lambda}(r_s)$ and $e^{\mathrm{ex}}_{N,\Lambda}(r_s)$ be the minimum of the energy per
electron relative to that of the Fermi sea over all 2-RDMs that satisfy the conditions and over all states, respectively, so that $e_{N,\Lambda}\le e^{\mathrm{ex}}_{N,\Lambda}$. Our main result, \cref{thm:two}, states that there is a constant $C$ with
\begin{equation}\label{eq:mainintro}
 \abs{e_{N,\Lambda}(r_s)-a\ln r_s}\le C,\qquad\abs{e^{\mathrm{ex}}_{N,\Lambda}(r_s)-a\ln r_s}\le C
\end{equation}
for all sufficiently small $r_s$, all $\Lambda\ge3$, and all closed-shell numbers with $Nr_s^3\ge6\pi^2$. Hence, the error of the method per electron remains bounded, uniformly in the size of the system and of the basis, while the correlation energy diverges. The last condition states that the spacing of the momentum grid is at most the inverse Bohr radius. We do not claim that this threshold is optimal, but the condition cannot be omitted entirely,
because at fixed $N$ and $\Lambda$ the energy $e_{N,\Lambda}^{\mathrm{ex}}$ is bounded as $r_s\to0$. The result is asymptotic: the constant $C$ is not computed, and no statement on the accuracy at metallic densities follows. We determine neither the constant $b$ in \cref{eq:gb} nor its analogue for the method.

We also prove that the method has a thermodynamic limit at every fixed density, not only at high density: as $\Lambda\to\infty$ and then $N\to\infty$, $e_{N,\Lambda}(r_s)$ converges to a number $e_\infty(r_s)$ (\cref{thm:three}). This is not evident for a relaxation, because restrictions and products of 2-RDMs, which correspond to the usual constructions for states, need not satisfy the conditions for a fixed number of electrons.

Several rigorous results on the exact energy are related to this work. The existence of the thermodynamic limit for jellium was proved by Lieb and Narnhofer~\cite{LiebNarnhofer1975}. Graf and Solovej proved that, at high density, the energy of jellium is the sum of the kinetic energy and the exchange energy of the Fermi sea up to a correction of lower order than the
latter~\cite{GrafSolovej1994}. The correlation energy has been studied in a mean-field regime, where the particles are confined to a torus of fixed size and the interaction is scaled by an inverse power of the number of particles: for regular potentials in \refscite{HainzlPortaRexze2020,Benedikter2021,ChristiansenHainzlNam2023RPA}, and for the Coulomb potential
in \refscite{ChristiansenHainzlNam2023,ChristiansenHainzlNam2026}, where an analogue of \cref{eq:gb} is proved that includes the constant; \refcite{ChristiansenHainzlNam2026} also contains a lower bound for interactions that are stronger than in this scaling.
We consider a different regime and a weaker statement. The size of the box and $r_s$ are independent, apart from the condition $Nr_s^3\ge6\pi^2$, and the error per electron is bounded, but it is not shown to tend to zero. The purpose of the present paper is the relaxation; the statement on $e^{\mathrm{ex}}_{N,\Lambda}$ is a by-product, because the two bounds hold for both quantities.

In the thermodynamic limit followed by the limit of high density, \refcite{BenedikterLillPortaSchlein2026} proves, for fermions without spin, that the random phase approximation gives an upper bound to the ground-state energy, up to an error of lower order than the correlation energy of this approximation. If lengths are measured in units proportional to $k_F^{-1/2}$, where $k_F$ is the Fermi momentum,
the ratio of the interaction to the kinetic energy of the electron gas depends on the density as in that work. The interaction is different, however: its Fourier transform is assumed there to be nonnegative, smooth, and compactly supported. This assumption excludes the Coulomb potential and, in units of $k_F$, the momentum transfers that are large compared with $\sqrt{r_s}$, from which the logarithm in \cref{eq:gb} arises.

For the same order of limits, a recent preprint, \refcite{ChenMaZhao2026}, states \cref{eq:gb}, including the value of the constant $b$, for the exact energy of electrons with spin and with the Coulomb interaction in neutral cubes with Dirichlet boundary conditions, and it reports a formalization of this theorem in the proof assistant Lean~\cite{Lean4}. For the exact energy, this is a sharper statement than \cref{eq:mainintro}, in which the error is only bounded.
In contrast, \cref{eq:mainintro} is an estimate for finite periodic systems that is uniform in the number of electrons and in the cutoff of the basis, and it applies to the relaxation, which \refcite{ChenMaZhao2026} does not consider.

The paper is organized as follows. \Cref{sec:setting} defines the model and the conditions, states the results, and explains the roles of the individual conditions. The proofs begin with \cref{sec:algebra}, which contains algebraic identities that hold in any finite basis. \Cref{sec:lower,sec:upper} prove the lower bound and an upper bound with the correct leading coefficient, which \cref{sec:leading}
combines. \Cref{sec:remainder} improves the upper bound to a bounded error. \Cref{sec:thermo} outlines the proof that the thermodynamic limit exists, and \cref{sec:conclusions} discusses the limitations and open questions. Readers who are interested in the results rather than in the proofs may proceed from \cref{sec:setting} to \cref{sec:thermo}. The \SM{} contains standard facts with proofs (\cref{app:states,app:lattice,app:wick}), the proof for the thermodynamic limit (\cref{app:thermo}), and describes the formalization in Lean (\cref{app:lean}).
\section{Theory}\label{sec:setting}
\subsection{The uniform electron gas in a periodic box}\label{sec:model}
We use Hartree atomic units and scale momenta by the Fermi momentum $k_F$ and energies by $k_F^2$. Let
$\lambda=1/k_F=r_s/\alpha$ with $\alpha=(9\pi/4)^{1/3}$, let $\Omega=3\pi^2N$ be
the dimensionless volume, and let $h=2\pi/\Omega^{1/3}$ be the spacing of the momentum grid. The one-particle basis
consists of the plane waves with $k\in h\mathbb Z^3$, $\abs{k}\le\Lambda$, and
both spins. We consider closed shells with $N/2$ electrons of each spin and
denote by $F$ the corresponding Fermi sea. The Hamiltonian is $H=T+\lambda V$,
\begin{equation}\label{eq:hamiltonian}
 T=\sum_{k,\sigma}\tfrac12\abs{k}^2a_{k\sigma}^\dagger a_{k\sigma},\qquad
 V=\frac1{2\Omega}\sum_{q\ne0}\frac{4\pi}{\abs{q}^2}
 \bigl(\rho_q^\dagger\rho_q-M_q\bigr),
\end{equation}
where $a_{k\sigma}$ annihilates an electron with momentum $k$ and spin $\sigma$, the momentum transfer $q$ runs over the nonzero vectors of $h\mathbb Z^3$, $\rho_q=\sum a_{k+q,\sigma}^\dagger a_{k\sigma}$, and
$M_q=\sum a_{k\sigma}^\dagger a_{k\sigma}$. The sums in $\rho_q$ and $M_q$ run over the $k$ and
$\sigma$ for which $k$ and $k+q$ belong to the basis, so that only finitely many $q$ contribute. The subtraction of $M_q$ removes the self-interaction, so that $V$ consists of products $a^\dagger a^\dagger aa$ as in the usual second-quantized form. The neutralizing
background removes the term $q=0$. In these units, the strength of the interaction is $\lambda$, which is proportional to $r_s$. Since the unit of energy is $k_F^2=\lambda^{-2}$ hartrees, an energy $\lambda^2$ corresponds to one hartree.
\subsection{\texorpdfstring{$N$}{N}-representability conditions}\label{sec:relaxation}
Let $a_i$, $1\le i\le m$, be the annihilation operators of a finite set of orthonormal spin orbitals. They satisfy the canonical anticommutation relations (CAR)
$\{a_i,a_j\}=0$ and $\{a_i,a_j^\dagger\}=\delta_{ij}$. A state $\Psi$ of $N$ electrons assigns to every operator $X$ the expectation value $\ev X=\langle\Psi\vert X\Psi\rangle$. The expectation value of a product that changes the number of electrons vanishes, and normal ordering expresses those of all other products of at most four creation and annihilation operators by the one- and two-electron reduced density matrices
\begin{equation}\label{eq:rdm}
 \gamma_{ij}=\ev{a_i^\dagger a_j},\qquad
 \Gamma^{ij}_{kl}=\tfrac12\ev{a_i^\dagger a_j^\dagger a_la_k},\qquad
 \sum_i\gamma_{ii}=N,\qquad\sum_{ij}\Gamma^{ij}_{ij}=\frac{N(N-1)}2 .
\end{equation}
In the variational 2-RDM method, $\gamma$ and $\Gamma$ are the variables, and $\ev\cdot$ is no longer the expectation value in a state. It is convenient to regard it as a linear functional that is defined only on the operators of degree at most four. Let $\cP_d$ be the
span of the products of at most $d$ operators $a_i$, $a_i^\dagger$, let
$\Nop=\sum_ia_i^\dagger a_i$, and let $N\ge1$ be an integer.

\begin{definition}\label{def:feasible}
A \emph{feasible point} is a linear functional $\ev{\cdot}$ on $\cP_4$ such that
\begin{enumerate}
\item $\ev1=1$, $\ev{X^\dagger}=\overline{\ev X}$ for every $X\in\cP_4$, and $\ev X=0$ for every
 monomial $X\in\cP_4$ that changes the number of electrons;
\item $\sum_i\ev{a_i^\dagger a_i}=N$ and
 $\sum_l\ev{a_i^\dagger a_l^\dagger a_la_j}=(N-1)\ev{a_i^\dagger a_j}$ for all $i,j$;
\item $0\le\gamma\le I$ for $\gamma_{ij}=\ev{a_i^\dagger a_j}$, and
 $\ev{X^\dagger X}\ge0$ for $X$ in the span of $a_ia_j$ (P), of
 $a_i^\dagger a_j^\dagger$ (Q), and of $a_i^\dagger a_j$ (G);
\item $(\Ttp)$ for all $A\in\spn\{a_i^\dagger a_ja_k\}$, repeated indices
 included, and all $L\in\spn\{a_i\}$,
 \begin{equation}\label{eq:t2p}
 \ev{(A+L)^\dagger(A+L)+AA^\dagger}\ge0 .
 \end{equation}
\end{enumerate}
For the electron gas, the particle-number conditions are imposed for each spin: with $N_\sigma=\sum_{s_i=\sigma}a_i^\dagger a_i$, where $s_i$ is the spin of orbital $i$,
\begin{equation}\label{eq:spincond}
 \ev{N_\sigma}=\frac N2,\qquad
 \sum_{s_l=\sigma}\ev{a_i^\dagger a_l^\dagger a_la_j}=\Bigl(\frac N2-\delta_{s_i\sigma}\Bigr)\ev{a_i^\dagger a_j}
\end{equation}
for $\sigma={\uparrow},{\downarrow}$ and all $i,j$. The second condition is the contraction $\ev{a_i^\dagger N_\sigma a_j}=\ev{(N_\sigma-\delta_{s_i\sigma})a_i^\dagger a_j}$ for a state with $N/2$ electrons of each spin, and the sum of \cref{eq:spincond} over $\sigma$ gives item 2. These conditions fix the number of electrons of each spin, but they do not require that the total spin vanish.
\end{definition}

The positivity conditions in items 3 and 4 can be written in the matrix form that is used in semidefinite programming; the remaining conditions are linear equations for $\gamma$ and $\Gamma$. For $X=\sum c_{kl}\,a_la_k$, $\sum c_{kl}\,a_l^\dagger a_k^\dagger$, and $\sum c_{kl}\,a_l^\dagger a_k$ in item 3, they state that the matrices
\begin{equation}\label{eq:pqgmatrices}
 P^{ij}_{kl}=\ev{a_i^\dagger a_j^\dagger a_la_k},\qquad
 Q^{ij}_{kl}=\ev{a_ia_ja_l^\dagger a_k^\dagger},\qquad
 G^{ij}_{kl}=\ev{a_i^\dagger a_ja_l^\dagger a_k}
\end{equation}
with the row index $(i,j)$ and the column index $(k,l)$ are positive semidefinite. Similarly, let $\mathcal A_I=a_i^\dagger a_ja_k$ for the composite index $I=(i,j,k)$. Then \cref{eq:t2p} for all $A=\sum c_I\mathcal A_I$ and $L=\sum c_la_l$ states that
\begin{equation}\label{eq:tpmatrix}
 \begin{pmatrix}\mathsf T&\mathsf X\\\mathsf X^\dagger&\gamma\end{pmatrix}\ge0,\qquad
 \mathsf T_{II'}=\ev{\mathcal A_I^\dagger\mathcal A_{I'}+\mathcal A_{I'}\mathcal A_I^\dagger},\qquad
 \mathsf X_{Il}=\ev{\mathcal A_I^\dagger a_l} .
\end{equation}
The products of six operators cancel in $\mathsf T$. With the normalization of \cref{eq:rdm}, $P^{ij}_{kl}=2\Gamma^{ij}_{kl}$ and $\mathsf X_{Il}=2\Gamma^{kj}_{li}$ for $I=(i,j,k)$. The block $\mathsf T$ alone gives the $T_2$ condition~\cite{Erdahl1978,Zhao2004}, which is \cref{eq:t2p} for $L=0$. The bordered condition $\Ttp$ is contained in the work of Erdahl~\cite{Erdahl1978} and was derived again by Braams, Percus, and Zhao~\cite{BraamsPercusZhao2007}.

The argument of \cref{eq:t2p} belongs to $\cP_4$ by \cref{lem:degree} below. No
value is assigned to operators of degree five or six, the two squares in
\cref{eq:t2p} are not assumed to be separately nonnegative, and no
representability by an $N$-electron state is assumed.
\subsection{Results}\label{sec:results}
For given $r_s$, $N$, and $\Lambda$ such that the basis contains the occupied orbitals of $F$, let $e_{N,\Lambda}(r_s)$ be the minimum over the feasible points of \cref{def:feasible}, including \cref{eq:spincond}, of $(\ev H-\ev H_F)/(N\lambda^2)$. It exists by \cref{lem:compact}. Let $e^{\mathrm{ex}}_{N,\Lambda}(r_s)$ be the minimum of the same quantity over the states of $N$ electrons with $N/2$ electrons of each spin. Since energies are measured in units of $k_F^2=\lambda^{-2}$, these are energies per electron relative to the Fermi sea, in hartrees. Every such state defines a feasible point (\cref{lem:state}), so that
$e_{N,\Lambda}\le e^{\mathrm{ex}}_{N,\Lambda}$. Let
\begin{equation}
 L(r_s)=\liminf_{N\to\infty}\liminf_{\Lambda\to\infty}e_{N,\Lambda}(r_s),\qquad
 U(r_s)=\limsup_{N\to\infty}\limsup_{\Lambda\to\infty}e_{N,\Lambda}(r_s),
\end{equation}
where $N$ runs through the closed-shell numbers. The following three theorems are the results of this paper.

\begin{theorem}[\pid{Thm II}]\label{thm:two}
Let $a=(1-\ln2)/\pi^2$. There are $r_0^*>0$ and $C$ such that, for $0<r_s\le r_0^*$, $\Lambda\ge3$, and every closed-shell number $N$ with $h\le\lambda$ (equivalently, $Nr_s^3\ge6\pi^2$),
\begin{equation}
 \abs{e_{N,\Lambda}(r_s)-a\ln r_s}\le C,\qquad \abs{e^{\mathrm{ex}}_{N,\Lambda}(r_s)-a\ln r_s}\le C .
\end{equation}
In particular, $\abs{L(r_s)-a\ln r_s}\le C$ and $\abs{U(r_s)-a\ln r_s}\le C$, and $0\le e^{\mathrm{ex}}_{N,\Lambda}-e_{N,\Lambda}\le2C$.
\end{theorem}

\begin{theorem}[\pid{Thm I}]\label{thm:one}
With $a=(1-\ln2)/\pi^2$,
\begin{equation}
 \lim_{r_s\to0}\frac{L(r_s)}{\ln r_s}=\lim_{r_s\to0}\frac{U(r_s)}{\ln r_s}=a .
\end{equation}
The same holds if $e_{N,\Lambda}$ is replaced by $e^{\mathrm{ex}}_{N,\Lambda}$.
\end{theorem}

\Cref{thm:one} is a consequence of \cref{thm:two}. We give a separate proof, because the trial-state bound that it needs has a shorter derivation (\cref{sec:upper}), which does not use the estimates to all orders in \cref{sec:remainder}. Neither theorem asserts that $e_{N,\Lambda}-a\ln r_s$ converges, and neither gives a practical value of $C$.

The third theorem concerns the limit of a large system at an arbitrary fixed density.

\begin{theorem}[\pid{Thm III}]\label{thm:three}
Let $r_s>0$. For every sufficiently large closed-shell number $N$, the limit $e_N(r_s)=\lim_{\Lambda\to\infty}e_{N,\Lambda}(r_s)$ exists and is finite. There is a real number $e_\infty(r_s)$ such that $e_N(r_s)\to e_\infty(r_s)$ as $N\to\infty$ through the closed-shell numbers. In particular, $L(r_s)=U(r_s)=e_\infty(r_s)$.
\end{theorem}

Together with \cref{thm:two}, this gives $\abs{e_\infty(r_s)-a\ln r_s}\le C$ for $0<r_s\le r_0^*$. The proof of \cref{thm:three} does not use \cref{thm:two,thm:one}, and it yields neither the value of $e_\infty(r_s)$ nor a rate of convergence. It is outlined in \cref{sec:thermo} and given in \cref{app:thermo} of the \SM{}.

The trial states of the upper bounds satisfy every condition that is necessary for $N$-representability with $N/2$ electrons of each spin. Hence, \cref{thm:two,thm:one} hold for every set of such conditions that contains those of \cref{def:feasible}, for example, if the $T_1$ condition is added. \Cref{thm:three} is proved only for the conditions of \cref{def:feasible}.

\subsection{Roles of the conditions and outline of the proof}\label{sec:outline}
This outline concerns \cref{thm:two,thm:one}. Let $x=K\sqrt\lambda$ with a large constant $K$. In units of the Fermi momentum, $\sqrt\lambda$ is the scale at which screening sets in. The proof of the lower bound treats the momentum transfers $q$ according to their size.

\emph{Small transfers, $0<\abs q<x$, and the $G$ condition.} The $G$ condition for $X=\rho_q$ states that $\ev{\rho_q^\dagger\rho_q}\ge0$. The interaction energy of a mode is therefore bounded from below by its value for completely suppressed density fluctuations. Together with the number of electrons and a count of the particle--hole excitations across the Fermi surface, this limits the energy that the relaxation gains from these modes to
$C\lambda x^2$ per electron. For $x=K\sqrt\lambda$, this is at most a constant in hartrees, although second-order
perturbation theory diverges there. Thus, long-wavelength density fluctuations do not change the logarithmic coefficient. The bound corresponds to the physical picture of screening, but no diagrams are summed.

\emph{Intermediate transfers, $x\le\abs q<8$, and the $\Ttp$ condition.} The logarithm comes from these transfers. The argument is a version of completing the square. In perturbation theory, a positive quadratic cost of an excitation amplitude compensates a linear interaction term and leaves a negative second-order energy. Here, the variables are reduced density matrices instead of amplitudes, and $\Ttp$ supplies the corresponding inequality. For an
orbital $i$ that is empty in the Fermi sea, let $b_i=a_i$, and for an occupied orbital, let $b_i=a_i^\dagger$; these are the annihilation operators of the excitations of the Fermi sea. By \cref{prop:eq6}, a part $w_i\ev{b_i^\dagger b_i}$ of the kinetic energy compensates an interaction term
$2\lambda\operatorname{Re}w_i\ev{b_i^\dagger X_i}$ with a cubic operator $X_i$, at the cost $\lambda^2w_i\ev{\{X_i,X_i^\dagger\}}$. The proof uses the linear terms of $\Ttp$, that is, the border in \cref{eq:tpmatrix}, to introduce $b_i$. The anticommutator is of degree at most four. After normal ordering, the weighted sum over $i$ contains a number $\mathcal D$, which corresponds to the second-order
energy of these transfers and satisfies $\mathcal D/N\le2a\ln(1/x)+C$. Its contribution to the lower bound is $-\mathcal D/N$ per electron in hartrees, which is at least $a\ln\lambda-C'$ because $x=K\sqrt\lambda$. The main difficulty is the rest of the anticommutator, which must be bounded by the other parts of the energy without
a loss of a logarithm and uniformly in $N$. This requires weights $w_i$ that depend on the energy of the orbital, and an estimate of sums over pairs with two different energy scales (\cref{lem:direct}).

\emph{Large transfers, $\abs q\ge8$.} They are controlled by the two-index conditions and the kinetic energy, uniformly in the cutoff $\Lambda$. The boundary between intermediate and large transfers is chosen for convenience and has no physical significance.

\emph{Upper bound.} We use the trial state $e^{\lambda B}F$, where $B$ is the skew-adjoint operator of first-order perturbation theory, that is, a unitary doubles ansatz with first-order amplitudes, restricted by smooth cutoffs to transfers below a fixed constant, and away from small transfers and from the Fermi surface. If the cutoff at small transfers is $y=\lambda^{1/2-\varepsilon}$, the parameter $\lambda/y^2=\lambda^{2\varepsilon}$ of the expansion of the energy tends to zero, and a Taylor expansion of fixed
order suffices for \cref{thm:one}, but a small fraction of the logarithm is lost. For the bounded error in \cref{thm:two}, we use the cutoff $x$. Then $\lambda/x^2=K^{-2}$ is small but does not tend to zero, and the terms of all orders have to be bounded together. We show in \cref{sec:remainder} that, after the second-order energy has been separated, the terms of order $n$ in the kinetic and in the interaction energy are at most $C^nK^{-2(n-2)}$, $n\ge3$, and $C^nK^{-2(n-1)}$, $n\ge2$, per electron in hartrees, so that both
series converge for large $K$. Bounds of the terms by operator norms alone are too large by a power of $x$ that does not depend on $n$.
The missing power is gained from the fact that every orbital has a definite occupation in $F$: the expectation value of a product of creation and annihilation operators vanishes unless the product leaves every occupation number unchanged (\cref{lem:tie}), which removes some of the sums over momenta.
\section{Algebraic consequences of the conditions}\label{sec:algebra}
The results of this section hold in any finite basis. They bring the $\Ttp$ condition into the form in which it is used for the lower bound, \cref{prop:eq6}, and bound sums over pair operators by occupation numbers, \cref{prop:conv}.
Put $J=(\Nop-N)/N$ and, for $A\in\spn\{a_i^\dagger a_ja_k\}$ and
$D,E\in\spn\{a_i\}$,
\begin{equation}
 \cT(A;D,E)=(A+D)^\dagger(A+D)+(A+E)(A+E)^\dagger .
\end{equation}

\begin{lemma}[\pid{A1.degree}]\label{lem:degree}
If $X$ and $Y$ are products of $m$ and $n$ generators with $m$ and $n$ odd,
then $\{X,Y\}\in\cP_{m+n-2}$. In particular, $\cT(A;D,E)\in\cP_4$, and
$\{X,X^\dagger\}\in\cP_4$ for $X=A+D$.
\end{lemma}
\begin{proof}
Interchanging two adjacent generators changes the sign of a product, up to a
multiple of the product with the two generators removed. Moving $Y$ through $X$
requires $mn$ interchanges, and $(-1)^{mn}=-1$. Hence, $XY+YX$ is a combination
of products of $m+n-2$ generators. The part of $\cT(A;D,E)$ outside $\cP_4$
is contained in $\{A^\dagger,A\}$, and both claims follow.
\end{proof}

\begin{lemma}[\pid{A1.contraction}]\label{lem:contraction}
At a feasible point, $\ev{J}=\ev{J^2}=0$ and $\ev{JX}=0$ for every
$X\in\spn\{1,a_i^\dagger a_j\}$.
\end{lemma}
\begin{proof}
The trace condition gives $\ev J=0$. The CAR give
$\Nop a_i^\dagger a_j=a_i^\dagger a_j+\sum_la_i^\dagger a_l^\dagger a_la_j$.
The contraction condition then gives
$\ev{\Nop a_i^\dagger a_j}=N\ev{a_i^\dagger a_j}$, that is,
$\ev{Ja_i^\dagger a_j}=0$. Summation over $i=j$ gives $\ev{J\Nop}=0$, so that
$\ev{J^2}=(\ev{J\Nop}-N\ev J)/N=0$.
\end{proof}

\begin{proposition}[\pid{A1.shift}]\label{prop:shift}
Let $A'=A+\Nop E/N$ and $L'=D-(N-1)E/N$. Then
$A'\in\spn\{a_i^\dagger a_ja_k\}$, $L'\in\spn\{a_i\}$, and
\begin{equation}\label{eq:shift}
 (A'+L')^\dagger(A'+L')+A'A'^\dagger=\cT(A;D,E)+JY+J^2\{E,E^\dagger\},
\end{equation}
where $Y=\{A^\dagger,E\}+\{E^\dagger,A\}+D^\dagger E+E^\dagger D+2EE^\dagger$.
Consequently, $\ev{\cT(A;D,E)}\ge0$ at every feasible point.
\end{proposition}
\begin{proof}
The operator $\Nop E$ is a combination of $a_i^\dagger a_ia_j$, which proves the
first two claims. Since $E$ lowers the number of electrons by one,
$\Nop E=E\Nop-E$ and $E^\dagger\Nop=\Nop E^\dagger-E^\dagger$. The first relation gives
\begin{equation}
 A'+L'=A+D+E\,\frac{\Nop-1-(N-1)}N=A+D+EJ,
\end{equation}
and, by taking the adjoint of $A'$,
\begin{equation}
 A'^\dagger=A^\dagger+E^\dagger\frac{\Nop}N=A^\dagger+E^\dagger+E^\dagger J .
\end{equation}
Each of $E^\dagger(A+D)$, $E^\dagger E$, $(A+E)E^\dagger$, and $EE^\dagger$, and
each adjoint, conserves the number of electrons and commutes with $J$.
Expanding the two squares therefore yields $\cT(A;D,E)$, the terms
\begin{equation}
 J\bigl[E^\dagger(A+D)+(A+D)^\dagger E+E(A+E)^\dagger+(A+E)E^\dagger\bigr]=JY,
\end{equation}
and $J^2(E^\dagger E+EE^\dagger)$, which is \cref{eq:shift}. By
\cref{lem:degree}, $\{A^\dagger,E\}$ and its adjoint belong to $\cP_2$. They
conserve the number of electrons, and so do the remaining terms of $Y$, so that
$Y\in\spn\{1,a_i^\dagger a_j\}$. The CAR also imply that $\{E,E^\dagger\}$ is a
number. All terms are in $\cP_4$, and \cref{lem:contraction} gives
$\ev{JY}=0$ and $\ev{J^2}\{E,E^\dagger\}=0$. The left side of \cref{eq:shift} has a
nonnegative expectation value by \cref{eq:t2p} with $(A,L)=(A',L')$.
\end{proof}

\begin{remark}
The operator $\Nop E$ contains monomials with repeated indices, so the index
range of $\Ttp$ cannot be restricted to distinct indices in this proof.
\end{remark}

Fix a reference determinant. Let $b_i=a_i$ for an empty orbital and
$b_i=a_i^\dagger$ for an occupied orbital, and let $n_i=\ev{b_i^\dagger b_i}$.

\begin{proposition}[\pid{A1.eq6}]\label{prop:eq6}
For each $i$, let $X_i\in\spn\{a_j^\dagger a_ka_l,a_j\}$ if $b_i=a_i$, and
$X_i^\dagger\in\spn\{a_j^\dagger a_ka_l,a_j\}$ if $b_i=a_i^\dagger$. For all
$w_i\ge0$ and all real $\lambda$, every feasible point satisfies
\begin{equation}\label{eq:eq6}
 \sum_iw_in_i+2\lambda\operatorname{Re}\Bigl\langle\sum_iw_ib_i^\dagger X_i\Bigr\rangle
 \ge-\lambda^2\sum_iw_i\ev{\{X_i,X_i^\dagger\}} .
\end{equation}
\end{proposition}
\begin{proof}
It suffices to prove, for each $i$,
\begin{equation}
 \ev{S_i}\ge0,\qquad
 S_i=(b_i+\lambda X_i)^\dagger(b_i+\lambda X_i)+\lambda^2X_iX_i^\dagger ,
\end{equation}
because $S_i=b_i^\dagger b_i+\lambda(b_i^\dagger X_i+X_i^\dagger b_i)
+\lambda^2\{X_i,X_i^\dagger\}$. Every term of this expression is in $\cP_4$ by
\cref{lem:degree}. If $b_i=a_i$, write $X_i=A+\ell$ with $A$ cubic and $\ell$
linear. Then $S_i=\cT(\lambda A;a_i+\lambda\ell,\lambda\ell)$. If
$b_i=a_i^\dagger$, write $X_i^\dagger=A+\ell$. Then
$(b_i+\lambda X_i)^\dagger=a_i+\lambda(A+\ell)$, so that
$S_i=\cT(\lambda A;\lambda\ell,a_i+\lambda\ell)$. In both cases,
\cref{prop:shift} applies.
\end{proof}

\begin{lemma}[\pid{A1.homog}]\label{lem:homog}
Let $X\in\spn\{a_i^\dagger a_j\}$ and $c\in\mathbb C$. Then
$\ev{(X+c)^\dagger(X+c)}\ge0$ at every feasible point.
\end{lemma}
\begin{proof}
Let $X'=X+c\Nop/N=X+c+cJ$, which belongs to $\spn\{a_i^\dagger a_j\}$. Since
$X$ commutes with $J$, the operators $X'^\dagger X'$ and $(X+c)^\dagger(X+c)$ differ by
$J\,[\,c(X+c)^\dagger+\bar c(X+c)\,]+\abs c^2J^2$, whose expectation value vanishes by
\cref{lem:contraction}. The claim follows from the G condition for $X'$.
\end{proof}

\Cref{prop:shift} states that, at a fixed number of electrons, $\Ttp$ does not become stronger if a one-index operator is also added in the second square of \cref{eq:t2p}. This equivalence of the particle and the hole form is not new; see \refcite{Nakata2026}, where it is attributed to \refcite{BraamsPercusZhao2007}. The identity
\eqref{eq:shift} and the decompositions in the proof of \cref{prop:eq6} were also checked with
exact integer arithmetic for four orbitals.

\subsection{A bound on sums over pair operators}
Let $c_k$ ($k\in\mathcal K$) be distinct operators that are all of the form $a_i$ or all of
the form $a_i^\dagger$, and let $d_l$ ($l\in\mathcal K'$) be a family with the same property.
Let $p_k$ and $q_l$ be elements of an abelian group (the signed momenta), and let
\begin{equation}
 Y_m=\sum_{p_k+q_l=m}u_kv_l\,c_kd_l,\qquad u_k,v_l\in\mathbb C .
\end{equation}

\begin{proposition}[\pid{A1.eq3}]\label{prop:conv}
If the momenta $q_l$ are distinct, then every feasible point satisfies
\begin{equation}\label{eq:conv}
 \sum_m\ev{Y_m^\dagger Y_m}\le\sum_k\abs{u_k}^2\sum_l\abs{v_l}^2\ev{d_l^\dagger d_l} .
\end{equation}
\end{proposition}
\begin{proof}
Let $Y'_m=\sum_{-p_k+q_l=m}\bar u_kv_l\,c_k^\dagger d_l$. Then
\begin{align}
 \sum_mY_m^\dagger Y_m&=\sum_{p_k+q_l=p_{k'}+q_{l'}}
 \bar u_ku_{k'}\bar v_lv_{l'}\,d_l^\dagger c_k^\dagger c_{k'}d_{l'},\\
 \sum_mY_m'^\dagger Y'_m&=\sum_{p_k+q_l=p_{k'}+q_{l'}}
 \bar u_ku_{k'}\bar v_lv_{l'}\,d_l^\dagger c_{k'}c_k^\dagger d_{l'},
\end{align}
where $k$ and $k'$ have been interchanged in the second line; the condition
$-p_{k'}+q_l=-p_k+q_{l'}$ is the same as that of the first line. Because
$\{c_k^\dagger,c_{k'}\}=\delta_{kk'}$, only $k=k'$ remains in the sum of the two lines. Then
$q_l=q_{l'}$, and hence $l=l'$. The sum is therefore
$\sum_k\abs{u_k}^2\sum_l\abs{v_l}^2d_l^\dagger d_l$. Each $Y'_m$ is a combination of products
of two operators of fixed types, so that $\ev{Y_m'^\dagger Y'_m}\ge0$ by P, Q, or G, with
\cref{lem:homog} for the constants that arise from normal ordering.
\end{proof}

\begin{remark}
The momenta $q_l$ must be distinct. For the one-electron state
$2^{-1/2}(a_1^\dagger+a_2^\dagger)|0\rangle$, the choice $c=a_3^\dagger$, $d_l=a_l$,
$q_1=q_2$, and $u=v_1=v_2=1$ gives $2$ on the left side of \cref{eq:conv} and $1$ on the right side. In the electron gas, the bound
is therefore applied for each type and spin separately.
\end{remark}
\section{Lower bound for the relaxation}\label{sec:lower}
This section proves that the energy of every feasible point is at least $a\ln r_s-C$ per electron (\cref{thm:lower}). The steps are the following. We express the energy relative to the Fermi sea by the operators $b_i$ (\cref{prop:decomp}), write the interaction terms that do not conserve the number of excitations as sums of products of one operator $b_i^\dagger$ and a cubic operator, and apply $\Ttp$ to these factors (\cref{sec:cubic}). We bound the operators that this produces by parts of the energy (\cref{sec:contraction}) and evaluate the remaining number, which contains the logarithm (\cref{sec:vacuum}). Several of these estimates use the kinetic energy. The excitation energy of each orbital is therefore divided into nonnegative parts, which depend on its distance from the Fermi surface, and each part is used only once. The transfers outside the range of the logarithm are treated in \cref{sec:transfers}, and \cref{sec:absorption} combines the estimates.

Let $R_{\mathrm o}$ and $R_{\mathrm e}$ be the radii of the highest occupied and the lowest
empty shells, and let $\mu=R_{\mathrm o}^2/2$, so that $\abs{k_j}^2\le2\mu<\abs{k_p}^2$ for occupied $j$ and empty $p$. Let
$E_i=\abs{\abs{k_i}^2/2-\mu}$ and $\bar E_i=\max(E_i,\lambda)$. In this section,
$0<\lambda\le\lambda_0\le1$, $h\le\lambda$, and $\Lambda\ge3$. The letter $C$ denotes constants
that do not depend on $N$, $\Omega$, $\Lambda$, $\lambda$, $q$, $s$, or the feasible point. Let
$n_i=\ev{b_i^\dagger b_i}$ and $D_*=\sum_in_i$. For $q\ne0$, let $\mathrm{ph}(q)$ be the set of
pairs $(p,j)$ of an empty orbital $p$ and an occupied orbital $j$ of the same spin with
$k_p-k_j=q$.

\begin{lemma}[\pid{A2.shell}]\label{lem:shell}
\begin{enumerate}
\item $\abs{2\mu-1}\le Ch$.
\item For $s\ge\lambda$, $\#\{i:\abs{k_i}\le10,\ \bar E_i\le s\}\le C\Omega s$.
\item For $s\ge\lambda$ and $0<r\le\abs q\le8$,
 $\#\{(p,j)\in\mathrm{ph}(q):\bar E_p+\bar E_j\le s\}\le C\Omega s^2/r$.
\end{enumerate}
\end{lemma}
\begin{proof}
Attach to each grid point the cube of side $h$ centered at it, and let
$\delta=\sqrt3h/2$. Note that $\Omega h^3=(2\pi)^3$, so that the $N/2$ occupied points of one
spin have total volume $4\pi/3$.

(1) The occupied points are those in the closed ball of radius $R_{\mathrm o}$, and also those
in the open ball of radius $R_{\mathrm e}$. For $R$ equal to either radius, the cubes cover the
open ball of radius $R-\delta$ and are contained in the ball of radius $R+\delta$. Hence,
$R-\delta\le1\le R+\delta$.

(2) Since $s\ge\lambda$, the condition is $\abs{\abs k^2-2\mu}\le2s$. Every point $k'$ of the
cube of $k$ satisfies $\abs{\abs{k'}^2-2\mu}\le2s+Ch\le Cs$ and $\abs{k'}\le11$. In the variable
$\abs{k'}^2$, the volume of this region is at most $2\pi\cdot11\cdot2Cs$. Division by $h^3$ and
the factor two for spin give the claim.

(3) Let $j$ also denote the momentum of the occupied orbital. The condition implies
$2\mu-2s\le\abs j^2\le2\mu$ and
$0\le\abs{j+q}^2-\abs j^2=2j\cdot q+\abs q^2\le2s$. The second relation confines
$j\cdot q/\abs q$ to an interval of length $s/r$. For the points of the cubes, this length
becomes at most $s/r+2\delta\le Cs/r$, because $r\le8$ and $h\le s$. For a fixed longitudinal
component, the squared transverse component lies in an interval of length at most $2s+Ch$, which
corresponds to an area of at most $Cs$. The volume is at most $Cs^2/r$.
\end{proof}

\begin{lemma}[\pid{A2.kinetic}]\label{lem:kinetic}
At every feasible point, $\ev T-\ev T_F=\sum_iE_in_i$, and
$0\le\sum_i(\bar E_i-E_i)n_i\le CN\lambda^2$.
\end{lemma}
\begin{proof}
The first claim follows from $\ev\Nop=N$ after $\mu(\Nop-N)$ is subtracted. In the second, only
orbitals with $E_i<\lambda$ contribute, each at most $\lambda$, and \cref{lem:shell}(2) with
$s=\lambda$ bounds their number by $C\Omega\lambda$.
\end{proof}

For $q\ne0$, let $B_q^\dagger=\sum_{(p,j)\in\mathrm{ph}(q)}a_p^\dagger a_j$ and
$A_q=\rho_q-B_q^\dagger-B_{-q}$. The operator $A_q$ collects the terms that connect two empty or
two occupied orbitals. Let $U_q=4\pi/\abs q^2$ on a finite set $Q$ of nonzero transfers with
$Q=-Q$, let $\abs q<8$ on $Q$, and let $V_Q$ be the part of $V$ with $q\in Q$.

\begin{proposition}[\pid{A2.decomp}]\label{prop:decomp}
At every feasible point,
\begin{equation}\label{eq:decomp}
\begin{aligned}
 \ev{V_Q}-\ev{V_Q}_F={}&\frac1{2\Omega}\sum_{q\in Q}U_q\ev{A_q^\dagger A_q}
 +\frac1\Omega\sum_{q\in Q}U_q\ev{B_q^\dagger B_q}\\
 &+2\operatorname{Re}\ev{W_{31}+W_{40}}+L,\qquad \abs L\le CD_*,
\end{aligned}
\end{equation}
where $W_{31}=\Omega^{-1}\sum_qU_qB_q^\dagger A_{-q}$ and
$W_{40}=(2\Omega)^{-1}\sum_qU_qB_q^\dagger B_{-q}^\dagger$.
\end{proposition}
\begin{proof}
We have $\rho_q^\dagger=\rho_{-q}$ and $A_q^\dagger=A_{-q}$. The commutator of two one-body
operators is the one-body operator of the commutator of their matrices. The matrix of $B_q^\dagger$ maps occupied orbitals to
empty orbitals with a shift $q$ of the momentum, and the matrix of $A_{-q}$ preserves the type
of the orbital and shifts the momentum by $-q$. The product of the two, in either order, would
map an orbital to the orbital of the same momentum and spin, that is, to itself, while changing
its type. Both products vanish, and
$[A_{-q},B_q^\dagger]=0$. Likewise, $[B_q^\dagger,B_{-q}^\dagger]=0$, and
\begin{equation}
 [B_q,B_q^\dagger]=\sum_{(p,j)\in\mathrm{ph}(q)}
 \bigl(1-b_p^\dagger b_p-b_j^\dagger b_j\bigr).
\end{equation}
Expansion of
$\rho_q^\dagger\rho_q=(A_{-q}+B_{-q}^\dagger+B_q)(A_q+B_q^\dagger+B_{-q})$ and addition of the
terms $q$ and $-q$ give the first four terms of \cref{eq:decomp} and the remainder
\begin{equation}
 \frac1{2\Omega}\sum_{q\in Q}U_q\bigl([B_q,B_q^\dagger]-M_q\bigr).
\end{equation}
The four terms vanish in the state $F$. Subtraction of the value of the remainder at $F$ leaves,
for each $q$, the sum over $\mathrm{ph}(q)$ of $-(n_p+n_j)$ and the change of $-\ev{M_q}$.
Each orbital occurs at most once in each of the two sums, so that their modulus is at most $2D_*$.
Finally, $\Omega^{-1}\sum_{0<\abs q<8}\abs q^{-2}\le C$ by \cref{lem:sums}.
\end{proof}

\subsection{Splitting of the quartic interaction terms}\label{sec:cubic}
Let $K\ge1$, let $x=K\sqrt\lambda$, and assume $x\le1$, so that $h\le\lambda\le x$. From now on,
$Q=\{q\ne0:x\le\abs q<8\}$, and
\begin{equation}\label{eq:weights}
 g_i=\tfrac1{16}\min\{\bar E_i,(x\bar E_i)^{1/2}\},\qquad
 d_i=\bar E_i-3g_i-\tfrac14\mathbf 1_{\abs{k_i}>2}\bar E_i\ge\tfrac9{16}\bar E_i .
\end{equation}
The constants $C$ do not depend on $K$ either. The weight $g_i$ is used once for $W_{31}$, the
weight $d_i$ is used once for $W_{40}$, and $2g_i$ and the last term of $d_i$ are kept in reserve.

Let $\pi_i=k_i$ and $\sigma_i=1$ for an empty orbital, and $\pi_i=-k_i$ and $\sigma_i=-1$ for an
occupied orbital. For orbitals of the same spin and of different types, let $\omega_{ij}=\sigma_i$, and let
$\omega_{ij}=0$ otherwise. Let $U_{ij}=U_{\pi_i+\pi_j}$, with $U_q=0$ for $q\notin Q$. Then
$B_q^\dagger=\sum b_p^\dagger b_j^\dagger$ over $\mathrm{ph}(q)$, and
\begin{equation}\label{eq:scatter}
 A_q=\sum_{a,u}S_{au}(-q)\,b_a^\dagger b_u,
\end{equation}
where $S_{au}(q)=\sigma_u$ if $a$ and $u$ have the same type and spin and $\pi_a=\pi_u-q$, and
$S_{au}(q)=0$ otherwise. This holds for $q\ne0$, which is the case for all $q\in Q$; for $q=0$, the reordering of occupied orbitals leaves a constant.

\begin{lemma}[\pid{A3.split}]\label{lem:split}
Let $f_i(j)=\omega_{ij}U_{ij}/[\Omega(g_i+g_j)]$ and
$C_i=\sum_jf_i(j)b_j^\dagger A_{-\pi_i-\pi_j}$. Let
\begin{equation}
 \Omega v_{imkl}=\omega_{im}\omega_{kl}U_{im}-\omega_{ik}\omega_{ml}U_{ik}
 +\omega_{il}\omega_{mk}U_{il}
\end{equation}
if $\pi_i+\pi_m+\pi_k+\pi_l=0$, and $v_{imkl}=0$ otherwise. Let $t^i_{mkl}=v_{imkl}/(d_i+d_m+d_k+d_l)$ and
$X_i=\frac16\sum_{mkl}t^i_{mkl}b_m^\dagger b_k^\dagger b_l^\dagger$. Then $v$ is antisymmetric,
\begin{equation}
 W_{31}=\sum_ig_ib_i^\dagger C_i,\qquad W_{40}=\sum_id_ib_i^\dagger X_i,
\end{equation}
and $C_i$ and $X_i$ satisfy the hypothesis of \cref{prop:eq6}. Moreover,
\begin{equation}\label{eq:vac}
 \sum_i\frac{d_i}6\sum_{mkl}\abs{t^i_{mkl}}^2=\mathcal D,\qquad
 \mathcal D=\sum_{i<m<k<l}\frac{\abs{v_{imkl}}^2}{d_i+d_m+d_k+d_l}.
\end{equation}
\end{lemma}
\begin{proof}
In $\sum_ig_ib_i^\dagger C_i$, a pair $(p,j)$ of an empty and an occupied orbital occurs in both
orders. The operators $b_p^\dagger b_j^\dagger$ and $b_j^\dagger b_p^\dagger$ and the factors
$\omega_{pj}$ and $\omega_{jp}$ have opposite signs, and the two coefficients add up to
$(g_p+g_j)/(g_p+g_j)=1$. For $W_{40}$, let $w_{imkl}=\omega_{im}\omega_{kl}U_{im}$ if the four momenta sum to
zero, and $w_{imkl}=0$ otherwise. Both orders within each pair contribute equally, so that
$W_{40}=(8\Omega)^{-1}\sum w_{imkl}b_i^\dagger b_m^\dagger b_k^\dagger b_l^\dagger$. The function $w$ changes sign
under exchanges within a pair and is invariant under the exchange of the pairs. Its
antisymmetrization is one third of the signed sum over the three pairings, that is,
$\Omega v/3$. Hence, $W_{40}=\frac1{24}\sum v_{imkl}b_i^\dagger b_m^\dagger b_k^\dagger b_l^\dagger$. Symmetrization over the
four indices replaces $d_i/(d_i+d_m+d_k+d_l)$ by $1/4$, which proves the second splitting and \cref{eq:vac}.
Every term of $W_{31}$ and $W_{40}$ conserves the number of electrons. Therefore, $C_i$ and $X_i$ change it in the
same way as $b_i$, and normal ordering of products of three operators yields only cubic and linear terms.
\end{proof}

\begin{lemma}[\pid{A3.eq7}]\label{lem:threeone}
Let $t^u_{ml}=-t^u_{lm}$, $D_{um}=\sum_lt^u_{ml}b_l^\dagger$,
$R_u^\dagger=\frac12\sum_{ml}t^u_{ml}b_m^\dagger b_l^\dagger$, and $G_{vu}=\frac12\sum_{ml}\overline{t^v_{ml}}t^u_{ml}$. Then
\begin{equation}\label{eq:paircomm}
 [R_v,R_u^\dagger]=\sum_mD_{vm}^\dagger D_{um}-G_{vu} .
\end{equation}
For $C=\sum_uR_u^\dagger b_u$ and $T_m=\sum_uD_{um}b_u$, consequently,
\begin{equation}\label{eq:threeone}
 \{C,C^\dagger\}=\sum_uR_u^\dagger R_u+\sum_mT_m^\dagger T_m-\sum_{vu}G_{vu}b_v^\dagger b_u,
\end{equation}
and the last sum has a nonnegative expectation value at every feasible point.
\end{lemma}
\begin{proof}
The CAR give $[b_k,R_u^\dagger]=D_{uk}$ and $\{D_{vm}^\dagger,D_{un}\}=\sum_l\overline{t^v_{ml}}t^u_{nl}$. Since
$R_v=\frac12\sum_mD_{vm}^\dagger b_m$,
\begin{equation}
 [R_v,R_u^\dagger]=\frac12\sum_mD_{vm}^\dagger D_{um}
 +\frac12\sum_{ml}\overline{t^v_{ml}}D_{ul}b_m
 =\frac12\sum_mD_{vm}^\dagger D_{um}-\frac12\sum_lD_{ul}D_{vl}^\dagger,
\end{equation}
which is \cref{eq:paircomm}. In $\{C,C^\dagger\}$, we write $b_ub_v^\dagger=\delta_{uv}-b_v^\dagger b_u$. Because $R_u^\dagger$
commutes with $b_v^\dagger$,
\begin{equation}
 \{C,C^\dagger\}=\sum_uR_u^\dagger R_u+\sum_{vu}b_v^\dagger[R_v,R_u^\dagger]b_u,
\end{equation}
and \cref{eq:paircomm} gives \cref{eq:threeone}. The last sum is $\frac12\sum_{ml}\beta_{ml}^\dagger\beta_{ml}$ with
$\beta_{ml}=\sum_ut^u_{ml}b_u$. In $\ev{\beta_{ml}^\dagger\beta_{ml}}$, the terms that combine an empty and an occupied orbital
change the number of electrons and vanish, and the others are nonnegative by $0\le\gamma\le I$.
\end{proof}

\begin{lemma}[\pid{A3.eq10}]\label{lem:triple}
For antisymmetric $t_{mkl}$, let
$X=\frac16\sum t_{mkl}b_m^\dagger b_k^\dagger b_l^\dagger$. Let also
$P_m^\dagger=\frac12\sum_{kl}t_{mkl}b_k^\dagger b_l^\dagger$, and $D_{mk}=\sum_lt_{mkl}b_l^\dagger$. Then
\begin{equation}\label{eq:triple}
 \{X,X^\dagger\}=\frac16\sum_{mkl}\abs{t_{mkl}}^2+\sum_mP_m^\dagger P_m-\frac12\sum_{mk}D_{mk}D_{mk}^\dagger,
\end{equation}
and the last sum has a nonnegative expectation value at every feasible point.
\end{lemma}
\begin{proof}
We have $X=\frac13\sum_mb_m^\dagger P_m^\dagger$ and $\{b_m,X\}=P_m^\dagger$. Hence,
\begin{equation}\label{eq:tripleone}
 \{X,X^\dagger\}=\frac13\sum_m\bigl(P_mP_m^\dagger-[P_m,X]b_m\bigr).
\end{equation}
With $P_m=\frac12\sum_kD_{mk}^\dagger b_k$, the CAR and the antisymmetry of $t$ give
\begin{equation}
 [P_m,X]=\sum_kP_k^\dagger D_{mk}^\dagger+\frac12\sum_{kl}\overline{t_{mkl}}D_{kl},\qquad
 \sum_m[P_m,X]b_m=-2\sum_kP_k^\dagger P_k+\frac12\sum_{kl}D_{kl}D_{kl}^\dagger .
\end{equation}
By \cref{eq:paircomm} with $v=u=m$, the sum of $P_mP_m^\dagger$ is
$\sum_mP_m^\dagger P_m-\sum_{mk}D_{mk}D_{mk}^\dagger+\frac12\sum\abs{t_{mkl}}^2$. Insertion in \cref{eq:tripleone}
proves \cref{eq:triple}. The last claim follows as in \cref{lem:threeone}.
\end{proof}

\begin{proposition}[\pid{A3.w31}]\label{prop:wthree}
Let $P_A=(2\Omega)^{-1}\sum_{q\in Q}U_q\ev{A_q^\dagger A_q}$. At every feasible point,
\begin{equation}\label{eq:wthree}
 \lambda^2\sum_ig_i\ev{\{C_i,C_i^\dagger\}}\le CK^{-2}\lambda P_A+C\lambda^2D_*/x .
\end{equation}
\end{proposition}
\begin{proof}
Fix $i$. By \cref{eq:scatter}, $C_i=\sum_uR_u^\dagger b_u$ with
\begin{equation}
 t^u_{ma}=f_i(m)S_{au}(\pi_i+\pi_m)-f_i(a)S_{mu}(\pi_i+\pi_a).
\end{equation}
\Cref{lem:threeone} bounds the expectation value by those of $\sum R_u^\dagger R_u$ and $\sum T_m^\dagger T_m$.
For fixed $m$, all terms of $T_m$ change the number of electrons by the same amount, so that P, Q, and G apply to $T_m$ and to its parts.
The first term of $t^u_{ma}$ contributes $f_i(m)A_{-\pi_i-\pi_m}$ to $T_m$. The second contributes
$T_m^{\mathrm{ex}}=-\sigma_m\sum_af_i(a)b_a^\dagger b_u$, where $u$ has the type and the spin of $m$ and
$\pi_u-\pi_a=\pi_i+\pi_m$.

\emph{Exchange terms.} In $T_m^{\mathrm{ex}}$, the orbital $a$ has the spin of $i$ and the opposite type.
For a fixed type and spin of $m$, distinct $m$ give distinct components $\pi_u-\pi_a$, and the $u$ have distinct momenta.
\Cref{prop:conv} applies with $d_u=b_u$. Similarly,
$R_u=\sigma_u\sum_jf_i(j)b_ab_j=-\sigma_u\sum_jf_i(j)b_jb_a$, where $a$ has the type and spin of $u$ and
$\pi_a+\pi_j=\pi_u-\pi_i$, and \cref{prop:conv} applies with $d_a=b_a$. Summation over types and spins gives
\begin{equation}\label{eq:exch}
 \sum_m\ev{T_m^{\mathrm{ex}\dagger}T_m^{\mathrm{ex}}}+\sum_u\ev{R_u^\dagger R_u}
 \le2D_*\sum_j\abs{f_i(j)}^2 .
\end{equation}

\emph{A sum over pairs.} Let $q\in Q$ with $r\le\abs q<2r$ and $r\ge x$ dyadic relative to $x$. If $(p,j)\in\mathrm{ph}(q)$,
then $\bar E_p+\bar E_j\le Cr$. If $s\le\bar E_p+\bar E_j<2s$, then the larger of the two is at least $s/2$, and
$g_p+g_j\ge c\min\{s,(xs)^{1/2}\}$. By \cref{lem:shell}(3),
\begin{equation}\label{eq:pairsum}
 \frac1\Omega\sum_{\pi_i+\pi_j=q}\frac{\omega_{ij}^2\,g_i}{(g_i+g_j)^2}
 \le C\sum_{s\le Cr}\frac{s^2}r\cdot\frac1s\Bigl(1+\bigl(\tfrac sx\bigr)^{1/2}\Bigr)\le C\bigl(\tfrac rx\bigr)^{1/2},
\end{equation}
where the sum on the left includes both orders, and $s$ runs over dyadic values with $s\ge\lambda$.

\emph{Conclusion.} By \cref{eq:pairsum}, the direct terms contribute at most
\begin{equation}
 \lambda^2\sum_{q\in Q}\frac{U_q^2}\Omega C\bigl(\tfrac rx\bigr)^{1/2}\ev{A_{-q}^\dagger A_{-q}}
 \le C\lambda\,P_A\,\sup_{r\ge x}\frac\lambda{r^2}\bigl(\tfrac rx\bigr)^{1/2}=C\lambda P_A\,\frac\lambda{x^2}=\frac{C\lambda P_A}{K^2} .
\end{equation}
By \cref{eq:exch,eq:pairsum}, the exchange terms contribute at most
\begin{equation}
 C\lambda^2D_*\frac1\Omega\sum_{q\in Q}U_q^2\bigl(\tfrac rx\bigr)^{1/2}
 \le C\lambda^2D_*\sum_{r\ge x}r^3\,r^{-4}\bigl(\tfrac rx\bigr)^{1/2}\le\frac{C\lambda^2D_*}x .
\end{equation}
Here, the number of $q$ with $r\le\abs q<2r$ is at most $C\Omega r^3$ because $r\ge x\ge h$.
\end{proof}

\begin{proposition}[\pid{A3.eq6use}]\label{prop:cubiccost}
Let $P_{im}^\dagger=\frac12\sum_{kl}t^i_{mkl}b_k^\dagger b_l^\dagger$. At every feasible point,
\begin{align}
 \sum_ig_in_i+2\lambda\operatorname{Re}\ev{W_{31}}&\ge-CK^{-2}\lambda P_A-C\lambda^2D_*/x,\\
 \sum_id_in_i+2\lambda\operatorname{Re}\ev{W_{40}}&\ge
 -\lambda^2\mathcal D-\lambda^2\sum_{im}d_i\ev{P_{im}^\dagger P_{im}} .
\end{align}
\end{proposition}
\begin{proof}
Combine \cref{prop:eq6,lem:split} with \cref{prop:wthree} for $w_i=g_i$, and with \cref{lem:triple} and
\cref{eq:vac} for $w_i=d_i$.
\end{proof}

\subsection{Direct and crossed contractions}\label{sec:contraction}
We bound the last term of \cref{prop:cubiccost}. Write $\lVert Y\rVert^2=\ev{Y^\dagger Y}$ for $Y$ in the span
of products of two operators $b_i$ that all change the number of electrons by the same amount. By P, Q, G, and \cref{lem:homog}, this
defines a seminorm, so that the triangle inequality and its integral version hold. Fix $i$ and $m$, and let
$q=\pi_i+\pi_m$, $D=d_i+d_m$, and $S=S_{kl}=d_k+d_l$.

\begin{lemma}[\pid{A4.sep}]\label{lem:sep}
With $P_{im}$ as in \cref{prop:cubiccost}, $P_{im}=\mathcal B_{im}-\mathcal Y_{im}$, where
\begin{equation}\label{eq:sep}
 \mathcal B_{im}=\frac{\omega_{im}U_q}\Omega\sum_{(k,l)\in\mathrm{ph}(-q)}\frac{b_lb_k}{D+S},\qquad
 \mathcal Y_{im}=\frac1\Omega\sum_{\pi_k+\pi_l=-q}\frac{\omega_{ik}\omega_{ml}U_{ik}}{D+S}\,b_lb_k .
\end{equation}
Both sums include the terms in which $k$ or $l$ coincides with $i$ or $m$.
\end{lemma}
\begin{proof}
The formula for $v$ holds for all ordered quadruples. In $\frac12\sum_{kl}t^i_{mkl}b_lb_k$, the first
pairing gives both orders of each pair in $\mathrm{ph}(-q)$ with equal contributions, and the second and third
pairings are related by the exchange of $k$ and $l$, under which $b_lb_k$ changes sign. For coinciding indices, only the sum
of the three pairings vanishes, not the individual terms, so that no term is omitted from \cref{eq:sep}.
\end{proof}

\begin{lemma}[\pid{A4.crossed}]\label{lem:crossed}
At every feasible point,
\begin{equation}\label{eq:crossed}
 \lambda^2\sum_{im}d_i\lVert\mathcal Y_{im}\rVert^2\le C\lambda^2(1+\abs{\ln\lambda})D_*/x .
\end{equation}
\end{lemma}
\begin{proof}
Fix $i$ and the type and spin of $m$. Then $k$ has the spin of $i$ and the opposite type, and $l$ has the
spin of $m$ and the opposite type. We use $(D+S)^{-1}=\int_0^\infty e^{-t(d_i+d_m+d_k+d_l)}\,dt$ and $b_lb_k=-b_kb_l$
for $k\ne l$; the term $k=l$ vanishes. The map $m\mapsto-\pi_i-\pi_m=\pi_k+\pi_l$ is injective, and the orbitals $l$ have distinct momenta. The
triangle inequality in $\ell^2(m)$, the bound $e^{-td_m}\le1$, and \cref{prop:conv} with $d_l=b_l$ give
\begin{equation}
 \Bigl(\sum_m\lVert\mathcal Y_{im}\rVert^2\Bigr)^{1/2}
 \le\frac1\Omega\int_0^\infty e^{-td_i}\Bigl(\sum_kU_{ik}^2\sum_ln_l\Bigr)^{1/2}dt
 \le\frac C{d_i}\Bigl(\frac{D_*}{\Omega x}\Bigr)^{1/2},
\end{equation}
because $\Omega^{-1}\sum_{q\in Q}U_q^2\le C/x$. The left side vanishes unless $U_{ik}\ne0$ for some $k$ of opposite type, and
then $\abs{k_i}\le10$. By \cref{lem:shell}(2), each dyadic shell $s\le\bar E_i<2s$ contributes at most
$C\Omega$ to $\sum_{\abs{k_i}\le10}d_i^{-1}$. There are at most $C(1+\abs{\ln\lambda})$ shells because
$\bar E_i\ge\lambda$. Multiplication by $\lambda^2d_i$ and summation over $i$ give \cref{eq:crossed}.
\end{proof}

For $q\in Q$ and $t\ge0$, let $\mathcal Z_{q,s}(t)$ be the sum of $S_{kl}e^{-tS_{kl}}b_lb_k$ over the pairs
$(k,l)\in\mathrm{ph}(q)$ with $s\le\max(\bar E_k,\bar E_l)<2s$, and let $T_s=s\sum n_i$ with the sum over $\abs{k_i}\le10$ and $s\le\bar E_i<2s$.
Here and below, $s$ and $w$ are dyadic multiples of $\lambda$.

\begin{lemma}[\pid{A4.pairs}]\label{lem:pairs}
At every feasible point, $\sum_{q\in Q}\lVert\mathcal Z_{q,s}(t)\rVert^2\le C\Omega s^2e^{-cst}\,T_s$, with absolute constants $C,c>0$.
\end{lemma}
\begin{proof}
All legs satisfy $\abs k\le10$. The pairs are divided into those with $\bar E_k\in[s,2s)$ and $\bar E_l<2s$, and
those with $\bar E_l\in[s,2s)$ and $\bar E_k<s$. For fixed types and spins, each set is a product set, if all transfers $q$ between legs with $\abs k\le10$ are admitted; those with $q\notin Q$ are admitted, because their squared norms are nonnegative and can be dropped after the application of \cref{prop:conv}. The operators $b_k$ and $b_l$ anticommute, and we
write the operator of the leg in $[s,2s)$, the deep leg, on the right. The factor
$S e^{-tS}=d_ke^{-td_k}e^{-td_l}+e^{-td_k}d_le^{-td_l}$ is a sum of two products. We apply \cref{prop:conv} for each
spin. There are at most $C\Omega s$ shallow legs, the deep legs satisfy $e^{-td}\le e^{-cst}$ and have a total occupation of at most $T_s/s$, and the
factor $d_k$ or $d_l$ is at most $2s$. Each of the terms is therefore at most $C\,\Omega s\cdot s^2e^{-cst}\cdot T_s/s$.
\end{proof}

\begin{lemma}[\pid{A4.direct}]\label{lem:direct}
Let $P_B=\Omega^{-1}\sum_{q\in Q}U_q\lVert B_q\rVert^2$ and $G_*=\sum_ig_in_i$. At every feasible point,
\begin{equation}\label{eq:direct}
 \lambda^2\sum_{im}d_i\lVert\mathcal B_{im}\rVert^2\le CK^{-2}\lambda P_B+CK^{-4}G_* .
\end{equation}
\end{lemma}
\begin{proof}
Since $(D+S)^{-1}=D^{-1}-D^{-1}S(D+S)^{-1}$ and $B_{-q}=\sum_{(k,l)\in\mathrm{ph}(-q)}b_lb_k$,
\begin{equation}
 \mathcal B_{im}=\frac{\omega_{im}U_q}{\Omega D}\bigl(B_{-q}-\mathcal E_q(D)\bigr),\qquad
 \mathcal E_q(D)=\int_0^\infty e^{-tD}\sum_s\mathcal Z_{-q,s}(t)\,dt .
\end{equation}
Let $r\le\abs q<2r$ with $r\ge x$ dyadic relative to $x$. By \cref{lem:shell}(3),
\begin{equation}\label{eq:outer}
 \sum_{\substack{\pi_i+\pi_m=q\\w\le D<2w}}\omega_{im}^2\frac{d_i}{D^2}\le\frac{C\Omega w}r,\qquad
 \sum_{\pi_i+\pi_m=q}\omega_{im}^2\frac{d_i}{D^2}\le C\Omega ,
\end{equation}
because $\bar E_i+\bar E_m\le4w$ for $D<2w$. The second bound follows from the first by summation over the dyadic $w$ with $\lambda\le w\le Cr$, which cover all $D$ because $D\ge\frac9{16}(\bar E_i+\bar E_m)\ge\frac98\lambda$. The term with $B_{-q}$ contributes at most
\begin{equation}
 C\lambda^2\sum_{q\in Q}\frac{U_q^2}\Omega\lVert B_{-q}\rVert^2\le C\lambda P_B\,\lambda\sup_{q\in Q}U_q\le CK^{-2}\lambda P_B .
\end{equation}
For the remaining term, we sum first over the $q$ of one shell $r$. The triangle inequality and
\cref{lem:pairs} give, for $w\le D<2w$,
\begin{equation}
 \Bigl(\sum_q\sup_{w\le D<2w}\lVert\mathcal E_q(D)\rVert^2\Bigr)^{1/2}
 \le\sum_{s\le Cr}\int_0^\infty e^{-tw}\bigl(C\Omega s^2T_s\bigr)^{1/2}e^{-cst/2}\,dt
 \le C\Omega^{1/2}\sum_{s\le Cr}\frac s{w+s}T_s^{1/2} .
\end{equation}
With \cref{eq:outer}, the contribution of the shell is at most
\begin{equation}
 C\lambda^2r^{-4}\sum_{w\le Cr}\Bigl(\sum_{s\le Cr}H_{ws}T_s^{1/2}\Bigr)^2,\qquad
 H_{ws}=\Bigl(\frac wr\Bigr)^{1/2}\frac s{w+s} .
\end{equation}
Since $\sum_wH_{ws}^2\le\sum_{w\le s}w/r+\sum_{w>s}s^2/(rw)\le3s/r$, we have
$\sum_{w,s\le Cr}H_{ws}^2\le C$, and the Cauchy--Schwarz inequality bounds the contribution by $C\lambda^2r^{-4}\sum_{s\le Cr}T_s$. Finally,
\begin{equation}
 \lambda^2\sum_{r\ge x}r^{-4}\sum_{s\le Cr}T_s\le\frac{C\lambda^2}{x^4}\sum_sT_s\min\{1,(x/s)^4\}
 \le\frac C{K^4}\sum_in_i\bar E_i\min\{1,(x/\bar E_i)^{1/2}\}=\frac{16C}{K^4}G_* .
\end{equation}
Here we used that each $\mathcal B_{im}$ belongs to only one $q$.
\end{proof}

\begin{proposition}[\pid{A4.main}]\label{prop:afour}
At every feasible point,
\begin{equation}\label{eq:afour}
\begin{aligned}
 \lambda^2\sum_i\Bigl[g_i\ev{\{C_i,C_i^\dagger\}}+d_i\ev{\{X_i,X_i^\dagger\}}\Bigr]\le{}&
 \lambda^2\mathcal D+\frac{C_1}{K^2}\lambda(P_A+P_B)+\frac{C_2}{K^4}G_*\\
 &+C_3\lambda^2(1+\abs{\ln\lambda})\frac{D_*}x .
\end{aligned}
\end{equation}
The constants $C_1$, $C_2$, and $C_3$ do not depend on $K$, $N$, $\Omega$, $\Lambda$, $\lambda$, or the feasible point.
\end{proposition}
\begin{proof}
By \cref{lem:triple} and \cref{eq:vac}, the second term on the left is at most
$\lambda^2\mathcal D+\lambda^2\sum_{im}d_i\lVert P_{im}\rVert^2$. Combine \cref{prop:wthree} with
\cref{lem:sep,lem:crossed,lem:direct} and $\lVert P_{im}\rVert^2\le2\lVert\mathcal B_{im}\rVert^2+2\lVert\mathcal Y_{im}\rVert^2$.
\end{proof}

\subsection{The vacuum term}\label{sec:vacuum}
The coefficient of the logarithm enters through $\mathcal D$. Recall that $x=K\sqrt\lambda$ with $K\ge1$, so that $\lambda\le x^2$; this is used only in the proof of \cref{prop:vacuum}. Let $D_{pjp'j'}=d_p+d_j+d_{p'}+d_{j'}$.

\begin{lemma}[\pid{A5.pairs}]\label{lem:vacpairs}
\begin{equation}\label{eq:vacpairs}
 \mathcal D\le\frac1{2\Omega^2}\sum_{q\in Q}U_q^2\sum_{(p,j)\in\mathrm{ph}(q)}
 \sum_{(p',j')\in\mathrm{ph}(-q)}\frac1{D_{pjp'j'}} .
\end{equation}
\end{lemma}
\begin{proof}
If $v_{imkl}\ne0$, two of the four orbitals are occupied and two are empty, so that at most two of the three pairings
contribute. If both contribute, all four spins are equal, and the two terms of $\Omega v_{imkl}$ have opposite
signs and moduli $U_q$ and $U_{q'}$. Since $U\ge0$, the square is at most $U_q^2+U_{q'}^2$. Hence, $\mathcal D$ is at most the sum of $U_q^2/(\Omega^2D)$
over all unordered pairs of disjoint particle-hole pairs with opposite transfers. The sum in \cref{eq:vacpairs} counts each of
them twice, and its terms with $p=p'$ or $j=j'$ are nonnegative.
\end{proof}

\begin{lemma}[\pid{A5.reg}]\label{lem:vacreg}
Let $\bar e_{pj}=\bar E_p+\bar E_j$. Then
\begin{equation}\label{eq:vacreg}
 \frac{\mathcal D}N\le\frac1{2N\Omega^2}\sum_{x\le\abs q<1/4}U_q^2\sum_{\mathrm{ph}(q),\,\mathrm{ph}(-q)}
 \frac1{\bar e_{pj}+\bar e_{p'j'}}+C .
\end{equation}
The sum over $q$ is empty if $x\ge1/4$.
\end{lemma}
\begin{proof}
Let $r\le\abs q<2r$, and let $s$ be a dyadic multiple of $\lambda$. By \cref{lem:shell}(3), there are at most
$(C\Omega s^2/r)^2$ terms in which the largest of the four energies $\bar E$ lies in $[s,2s)$, and there are none unless $s\le Cr$. The number of $q$ in the shell is at most $C\Omega r^3$,
because $r\ge x/2\ge h/2$.

For $r\ge1/8$, the contribution of the shell to the right side of \cref{eq:vacpairs}, divided by $N$, is at most
$Cr^{-4}r^3\sum_{s\le Cr}s^4r^{-2}s^{-1}\le C$, and there are finitely many such shells. For $\abs q<1/4$, we have $h\le\lambda\le x<1/4$. By the proof of \cref{lem:shell}(1), the occupied orbitals satisfy $\abs k\le1+\sqrt3h/2$, so that all orbitals of $\mathrm{ph}(\pm q)$ satisfy $\abs k<2$. Then
$0\le\bar E_i-d_i=3g_i\le C\min\{\bar E_i,(x\bar E_i)^{1/2}\}$, and
\begin{equation}
 0\le\frac1{D_{pjp'j'}}-\frac1{\bar e_{pj}+\bar e_{p'j'}}\le\frac Cs\min\{1,(x/s)^{1/2}\} .
\end{equation}
The resulting cost of a shell is at most $C\sum_{s\le Cr}(s/r)^3\min\{1,(x/s)^{1/2}\}\le C(x/r)^{1/2}$, and the sum over $r\ge x/2$ is bounded.
\end{proof}

For $0<u\le1$, let
\begin{equation}
 f_u(t)=\frac{[\min\{2ut,\,1-(t-u/2)^2\}]_+}{2u},\qquad
 F(u)=\int_0^\infty\!\!\int_0^\infty\frac{f_u(t)f_u(t')}{t+t'}\,dt\,dt' .
\end{equation}
If $\abs q=u$ and $t=k\cdot q/u+u/2$, then $(\abs{k+q}^2-\abs k^2)/2=ut$, and the set of $k$ with $\abs k<1<\abs{k+q}$ has a cross section of area
$2\pi uf_u(t)$ at fixed $t>0$. Let
\begin{equation}
 \nu_u(s)=\frac2{(2\pi)^3}\int_0^{s/u}2\pi uf_u(t)\,dt .
\end{equation}

\begin{lemma}[\pid{A5.count}]\label{lem:vaccount}
Let $x\le\abs q=u<1/4$, and let $n_q(s)$ be the number of pairs in $\mathrm{ph}(q)$ with $\bar e_{pj}\le s$. Then $n_q(s)=0$ for
$s<2\lambda$, and for $s\ge2\lambda$,
\begin{equation}\label{eq:vaccount}
 \Omega^{-1}n_q(s)\le\nu_u(s)+Ch\min\{s/u,1\} .
\end{equation}
\end{lemma}
\begin{proof}
The first claim follows from $\bar E\ge\lambda$. Let $s\ge2\lambda\ge2h$, and let $k$ be the momentum of the occupied orbital of a pair that is counted.
Then $E_p+E_j=ut$ with $0\le t\le s/u$. By \cref{lem:shell}(1) and its proof, $\abs k\le1+Ch$ and $\abs{k+q}\ge1-Ch$. Every point of the cube of side $h$ around $k$
satisfies the same conditions with larger constants, and $-Ch\le t\le s/u+Ch$. The volume of the set defined by these conditions exceeds that of the set with
$\abs k<1<\abs{k+q}$ and $0<t\le s/u$ for three reasons. The change of the two radii
increases the area of every cross section by at most $Ch$, which costs at most $Ch(s/u+h)$. The additional interval at $s/u$ costs at most
$Ch(s+h)$, because the area is at most $2\pi ut+Ch$. The additional interval at zero costs at most $Ch^2$. Since $h\le s$ and $u\le1$, the sum is at most $Chs/u$. Division by
$(2\pi)^3=\Omega h^3$ and the factor two for spin give \cref{eq:vaccount} with $s/u$ in place of the minimum. Since $ut\le Cu$ on
$\mathrm{ph}(q)$ and $\lambda\le x\le u$, $n_q$ is constant for $s\ge Cu$. As $\nu_u$ is nondecreasing, the bound at $s=Cu$ applies to all larger $s$.
\end{proof}

\begin{lemma}[\pid{A5.lattice}]\label{lem:vaclattice}
For $x\le\abs q=u<1/4$,
\begin{equation}
 \frac1{\Omega^2}\sum_{\mathrm{ph}(q),\,\mathrm{ph}(-q)}\frac1{\bar e_{pj}+\bar e_{p'j'}}
 \le\frac u{4\pi^4}F(u)+Ch .
\end{equation}
\end{lemma}
\begin{proof}
For $e,e'>0$, $(e+e')^{-1}=\int_e^\infty\!\int_{e'}^\infty2(s+s')^{-3}\,ds\,ds'$. Hence, the left side equals
\begin{equation}
 \int_0^\infty\!\!\int_0^\infty\frac{2\,n_q(s)\,n_{-q}(s')}{\Omega^2(s+s')^3}\,ds\,ds',
\end{equation}
which is nondecreasing in both counting functions. We insert \cref{eq:vaccount}. The same identity shows that the product of the two
functions $\nu_u$ contributes
$(u/(2\pi^2))^2\iint f_u(t)f_u(t')(ut+ut')^{-1}dt\,dt'=uF(u)/(4\pi^4)$. For the products with an error term, let $m(s)=\min\{s/u,1\}$. Then
\begin{equation}
 \int_0^\infty\frac{m(s')}{(s+s')^3}\,ds'\le C\min\Bigl\{\frac1{us},\frac1{s^2}\Bigr\} .
\end{equation}
Since $f_u(t)\le t$ and $f_u(t)=0$ for $t>1+u/2$, we have $\nu_u(s)\le C\min\{s^2/u,u\}$, and each mixed term is at most
\begin{equation}
 Ch\int_0^u\frac{s^2}u\,\frac{ds}{us}+Ch\int_u^\infty\frac{u\,ds}{s^2}\le Ch .
\end{equation}
The product of the two error terms is at most $Ch^2\bigl(\int_0^uu^{-2}ds+\int_u^\infty s^{-2}ds\bigr)\le Ch^2/u\le Ch$, because $h\le x\le u$.
\end{proof}

\begin{lemma}[\pid{A5.coeff}]\label{lem:coeff}
For $0<u\le1$, $F(u)\le(1+u/2)^3F_0$ with
\begin{equation}
 F_0=\int_0^1\!\!\int_0^1\frac{tt'}{t+t'}\,dt\,dt'=\tfrac23(1-\ln2) .
\end{equation}
\end{lemma}
\begin{proof}
The first claim follows from the bounds on $f_u$ in the preceding proof and from scaling. By symmetry,
$F_0=2\int_0^1t^2\,dt\int_0^1z(1+z)^{-1}\,dz=\frac23(1-\ln2)$.
\end{proof}

\begin{proposition}[\pid{A5.main}]\label{prop:vacuum}
With $a=(1-\ln2)/\pi^2$,
\begin{equation}\label{eq:vacuum}
 \frac{\mathcal D}N\le2a\ln\frac1x+C .
\end{equation}
The constant does not depend on $K$, $N$, $\Omega$, $\Lambda$, or $\lambda$.
\end{proposition}
\begin{proof}
If $x\ge1/4$, the claim follows from \cref{lem:vacreg} and $\ln(1/x)\ge0$. Let $x<1/4$. By \cref{lem:vacreg,lem:vaclattice,lem:coeff} and $U_q^2=16\pi^2\abs q^{-4}$,
\begin{equation}
 \frac{\mathcal D}N\le\frac{2F_0}{\pi^2N}\sum_{x\le\abs q<1/4}\bigl(\abs q^{-3}+C\abs q^{-2}\bigr)
 +\frac{Ch}N\sum_{x\le\abs q<1/4}\abs q^{-4}+C .
\end{equation}
Dyadic shells and $\Omega=3\pi^2N$ show that the second and the third sums contribute at most $C$ and $Ch/x$. In the first, every point $q'$ of the cube
of side $h$ around $q$ satisfies $\abs q\ge\abs{q'}-\delta$ with $\delta=\sqrt3h/2\le x/4$. Therefore,
\begin{equation}
 h^3\sum_{x\le\abs q<1/4}\abs q^{-3}\le4\pi\int_{x-\delta}^{1/4+\delta}\frac{\varrho^2\,d\varrho}{(\varrho-\delta)^3}
 \le4\pi\ln\frac1x+C\Bigl(1+\frac hx\Bigr) .
\end{equation}
Since $h^{-3}=3\pi^2N/(2\pi)^3$, the factor of $\ln(1/x)$ is
\begin{equation}
 \frac{2F_0}{\pi^2}\cdot\frac{3\pi^2}{8\pi^3}\cdot4\pi=\frac{3F_0}{\pi^2}=2a ,
\end{equation}
and $h\le x$.
\end{proof}

\subsection{Small and large transfers}\label{sec:transfers}
Let $V_<$ and $V_>$ be the parts of $V$ with $0<\abs q<x$ and $\abs q\ge8$, and let
$\mathcal T_>=\sum_{\abs{k_i}>2}E_in_i$. From now on, $x<1$, and $\lambda_0$ is so small that $2\mu\le2$; the latter condition does not depend on $K$.

\begin{lemma}[\pid{A6.low}]\label{lem:low}
At every feasible point, $\lambda(\ev{V_<}-\ev{V_<}_F)\ge-CN\lambda x^2$.
\end{lemma}
\begin{proof}
By G, $\ev{\rho_q^\dagger\rho_q-M_q}\ge-N$. Since $\Lambda\ge3$, $k+q$ belongs to the basis for every occupied $k$, so that the corresponding value at $F$ is
$\abs{\mathrm{ph}(q)}-N$. The occupied momenta of $\mathrm{ph}(q)$ lie in a
spherical layer of width at most $\abs q$ inside the closed ball of radius $R_{\mathrm o}$. Comparison with the cubes of side $h\le\abs q$ gives
$\abs{\mathrm{ph}(q)}\le C\Omega(\abs q+h)\le CN\abs q$. Finally, $\Omega^{-1}\sum_{0<\abs q<x}\abs q^{-1}\le Cx^2$ by \cref{lem:sums}.
\end{proof}

For large transfers, let $P=8\cdot2^j$ with $j\ge0$, and consider $P\le\abs q<2P$. Let $\mathsf L$ be the set of orbitals with $\abs k\le P/4$, let
$\mathsf H$ be the set of all other orbitals, and let $N_{\mathsf H}$ be the expected number of electrons in $\mathsf H$. In this subsection only, $B_q^\dagger$ denotes the part
of $\rho_q$ that maps $\mathsf L$ to $\mathsf H$, and $A_q$ the part that maps $\mathsf H$ to $\mathsf H$. No term of $\rho_q$ maps $\mathsf L$ to $\mathsf L$, so that
$\rho_q=A_q+B_q^\dagger+B_{-q}$.

\begin{lemma}[\pid{A6.uvid}]\label{lem:uvid}
Let $\widehat n_k$ denote the operator $a_k^\dagger a_k$, and let
\begin{equation}
 R_q=-\sum_{k\in\mathsf L,\,k+q\in\mathsf H}\widehat n_{k+q}-\sum_{k\in\mathsf H,\,k+q\in\mathsf L\cup\mathsf H}\widehat n_k .
\end{equation}
Then
\begin{equation}\label{eq:uvid}
 \sum_{\pm q}(\rho_q^\dagger\rho_q-M_q)=\sum_{\pm q}\Bigl[(A_q+2B_{-q})^\dagger(A_q+2B_{-q})
 -2B_{-q}^\dagger B_{-q}+B_q^\dagger B_{-q}^\dagger+B_{-q}B_q+R_q\Bigr] .
\end{equation}
\end{lemma}
\begin{proof}
As in the proof of \cref{prop:decomp}, $[A_{-q},B_q^\dagger]=0$ and $A_q^\dagger=A_{-q}$. In the expansion of $\rho_q^\dagger\rho_q$, the term $A_q^\dagger B_q^\dagger=B_q^\dagger A_{-q}$
is the term $B_{-q}^\dagger A_q$ of the expansion for $-q$. Hence, the sum over $\pm q$ contains $2(B_{-q}^\dagger A_q+A_q^\dagger B_{-q})$, and the square is completed at the cost
$-4B_{-q}^\dagger B_{-q}$. The products $B_{-q}^\dagger B_{-q}$ and $B_qB_q^\dagger=B_q^\dagger B_q+[B_q,B_q^\dagger]$ restore two of these four terms. Finally,
$[B_q,B_q^\dagger]=\sum_{k\in\mathsf L,\,k+q\in\mathsf H}(\widehat n_k-\widehat n_{k+q})$, and the terms $\widehat n_k$ with $k\in\mathsf L$ cancel those in $M_q$, because $k+q$ belongs to $\mathsf H$ if it belongs to the basis.
\end{proof}

\begin{lemma}[\pid{A6.uv}]\label{lem:uv}
If $\lambda_0$ is sufficiently small, then at every feasible point
\begin{equation}\label{eq:uv}
 \lambda(\ev{V_>}-\ev{V_>}_F)\ge-\tfrac18\mathcal T_>-CN\lambda^2 .
\end{equation}
\end{lemma}
\begin{proof}
The value at $F$ vanishes, because $k+q$ is not occupied if $k$ is occupied and $\abs q\ge8$. Let $Nt_>=\sum_{\abs k>2}\abs k^2\ev{\widehat n_k}$. For $\abs k>2$, $E\ge\abs k^2/2-1\ge\abs k^2/4$, so that
$Nt_>\le4\mathcal T_>$. Moreover, $N_{\mathsf H}\le16Nt_>/P^2$ because $P/4\ge2$. We insert \cref{eq:uvid}, drop the square by G, and bound the other terms for the transfers of one shell.

\emph{Terms without pair creation.} By \cref{prop:conv} with $u$ supported in $\mathsf L$ and with $d_l=a_l$, $l\in\mathsf H$, for each of the two spins, whose sum costs a factor two in the squares, $\sum_q\ev{B_q^\dagger B_q}\le C\Omega P^3N_{\mathsf H}$. Since $\ev{R_q}\ge-2N_{\mathsf H}$ and the shell contains at most $C\Omega P^3$ transfers,
these terms cost at most $C\lambda\Omega^{-1}P^{-2}\Omega P^3N_{\mathsf H}\le C\lambda Nt_>/P$.

\emph{Pair creation.} Let $\mathsf L_2$ be the set of orbitals with $\abs k\le2$, let $\mathsf L_s=\{k\in\mathsf L:s/2<\abs k\le s\}$ for $s=4,8,\dots$, and let $N_s$ be the expected number of electrons in $\mathsf L_s$.
Write $B_{q,s}^\dagger$ for the part of $B_q^\dagger$ that starts in $\mathsf L_s$. Since $B_{q,t}^\dagger$ and $B_{-q,s}^\dagger$ commute, it suffices in the sum over $\pm q$ to consider
$t\le s$, with a factor two. The final orbitals of $B_{-q,s}^\dagger$ satisfy $\abs k\le3P$. The Cauchy--Schwarz inequality, which follows from G, and \cref{prop:conv} for both factors give
\begin{equation}
 \sum_q\abs{\ev{B_{q,t}^\dagger B_{-q,s}^\dagger}}
 \le\Bigl(\sum_q\ev{B_{q,t}^\dagger B_{q,t}}\Bigr)^{1/2}\Bigl(\sum_q\ev{B_{-q,s}B_{-q,s}^\dagger}\Bigr)^{1/2}
 \le C\bigl(\Omega t^3N_{\mathsf H}\,\Omega P^3N_s\bigr)^{1/2} .
\end{equation}
Furthermore, $\sum_{t\le s}t^{3/2}\le Cs^{3/2}$, $N_2\le N$, and $s^2N_s\le4\sum_{k\in\mathsf L_s}\abs k^2\ev{\widehat n_k}$ for $s\ge4$. By the Cauchy--Schwarz inequality and $\sum_{s\le P/2}s\le P$,
\begin{equation}
 \sum_ss^{3/2}N_s^{1/2}\le C\sqrt N\bigl(1+\sqrt{Pt_>}\bigr) .
\end{equation}
The cost of the shell is at most
\begin{equation}
 \frac{C\lambda}{\Omega P^2}\,\Omega P^{3/2}N_{\mathsf H}^{1/2}\sqrt N\bigl(1+\sqrt{Pt_>}\bigr)
 \le C\lambda N\bigl(P^{-3/2}\sqrt{t_>}+P^{-1}t_>\bigr) .
\end{equation}

\emph{Conclusion.} Summation over $P=8\cdot2^j$ gives the total cost $C\lambda N(\sqrt{t_>}+t_>)\le N\bigl(\tfrac1{64}+C\lambda\bigr)t_>+CN\lambda^2$. For small $\lambda$, this is at most
$\frac1{32}Nt_>+CN\lambda^2\le\frac18\mathcal T_>+CN\lambda^2$. No constant depends on $\Lambda$.
\end{proof}

\subsection{Conclusion of the lower bound}\label{sec:absorption}
\begin{proposition}[\pid{A6.total}]\label{prop:total}
There is an absolute constant $\lambda_0>0$ such that, for every $K\ge1$ and $0<\lambda\le\lambda_0$ with $x=K\sqrt\lambda<1$, at every feasible point,
\begin{equation}\label{eq:total}
\begin{aligned}
 \ev H-\ev H_F\ge{}&-\lambda^2\mathcal D+\Bigl(1-\frac{C_1}{K^2}\Bigr)\lambda(P_A+P_B)+\Bigl(2-\frac{C_2}{K^4}\Bigr)G_*\\
 &+\tfrac18\mathcal T_>-C_3\Bigl(\lambda+\lambda^2\,\frac{1+\abs{\ln\lambda}}x\Bigr)D_*-CN(\lambda^2+\lambda x^2) .
\end{aligned}
\end{equation}
The constants do not depend on $K$, $N$, $\Omega$, $\Lambda$, $\lambda$, or the feasible point.
\end{proposition}
\begin{proof}
By \cref{lem:kinetic}, $\ev T-\ev T_F\ge\sum_i\bar E_in_i-CN\lambda^2$. We use the decomposition $\bar E_i=d_i+g_i+2g_i+\frac14\mathbf 1_{\abs{k_i}>2}\bar E_i$, in which each part occurs once. The parts
$g_i$ and $d_i$ compensate $W_{31}$ and $W_{40}$ by \cref{prop:eq6,lem:split}, at the cost given by \cref{prop:afour}. The part $2g_i$ yields $2G_*$. The last part is at least
$\frac14\mathcal T_>$, of which \cref{lem:uv} uses one half. The remaining terms are those of \cref{prop:decomp}, where $\lambda\abs L\le C\lambda D_*$, and of \cref{lem:low}.
\end{proof}

\begin{lemma}[\pid{A6.absorb}]\label{lem:absorb}
Let $c>0$, $M\ge\max\{1,16c\}$, and $M\lambda\le x$. At every feasible point, $c\lambda D_*\le G_*+C_MN\lambda^2$.
\end{lemma}
\begin{proof}
If $\bar E_i\ge M\lambda$, then $(x\bar E_i)^{1/2}\ge M\lambda$, so that $g_i\ge M\lambda/16\ge c\lambda$. The other orbitals satisfy $\abs{k_i}\le10$ and $n_i\le1$. By \cref{lem:shell}(2), their number is at most $C\Omega M\lambda$.
\end{proof}

\begin{theorem}[\pid{A}]\label{thm:lower}
There are constants $\lambda_0>0$ and $C$ with the following property. Let $0<\lambda\le\lambda_0$, $\Lambda\ge3$, and let $N$ be a closed-shell number with $h\le\lambda$. Then every feasible point satisfies
\begin{equation}\label{eq:lower}
 \frac{\ev H-\ev H_F}{N\lambda^2}\ge a\ln r_s-C,\qquad a=\frac{1-\ln2}{\pi^2} .
\end{equation}
The constant does not depend on $N$, $\Lambda$, $\lambda$, or the feasible point.
\end{theorem}
\begin{proof}
The constants are chosen in the order $K$, $M$, $\lambda_0$: the constants $C_1$, $C_2$, $C_3$ are absolute, $K$ depends on $C_1$ and $C_2$, $M$ on $C_3$, and $\lambda_0$ on $K$ and $M$. Fix $K\ge2$ with $C_1\le K^2$ and $C_2\le K^4$. In \cref{eq:total}, the terms with $P_A$, $P_B$, and $\mathcal T_>$ are then nonnegative, and at least $G_*$ remains. Since
$\sqrt\lambda(1+\abs{\ln\lambda})\le2$ for $0<\lambda\le1$, we have $\lambda^2(1+\abs{\ln\lambda})/x\le\lambda$. \Cref{lem:absorb} with $c=2C_3$ and a fixed $M$ bounds the term with $D_*$ by
$G_*+CN\lambda^2$. The condition $M\lambda\le x$ holds for small $\lambda$. Moreover, $\lambda x^2=K^2\lambda^2$. With \cref{prop:vacuum},
\begin{equation}
 \frac{\ev H-\ev H_F}{N\lambda^2}\ge-2a\ln\frac1x-C=a\ln\lambda+2a\ln K-C ,
\end{equation}
and $\lambda=r_s/\alpha$ gives the claim.
\end{proof}

Since energies are measured in units of $k_F^2=\lambda^{-2}$, the left side of \cref{eq:lower} is the energy per electron relative to the Fermi sea in Hartree units.
\section{Upper bound with the correct leading coefficient}\label{sec:upper}
Every normalized state in the given basis with $N/2$ electrons of each spin gives an upper bound to $e^{\mathrm{ex}}_{N,\Lambda}$ and hence to $e_{N,\Lambda}$. In this section, we evaluate the energy of a unitary doubles ansatz with first-order amplitudes. The amplitudes are cut off at small transfers, where first-order perturbation theory fails, and the cutoff is chosen slightly larger than $\sqrt{r_s}$, so that a Taylor expansion of fixed order suffices.
In this section, $0<\varepsilon<\frac12$, $0<\delta<\frac1{64}$, and the integer $m$ are fixed, and $C$ denotes constants that may depend on them, but not on
$N$, $\Omega$, $\Lambda$, or $\lambda$. Let
\begin{equation}
 y=\lambda^{1/2-\varepsilon},\qquad \theta=\lambda/y^2=\lambda^{2\varepsilon},\qquad u_0=\tfrac18 .
\end{equation}
We consider closed shells with $h\le\lambda$, so that $h/y\le\lambda^{1/2+\varepsilon}\to0$ as $\lambda\to0$. By \cref{lem:state}, every normalized state of $N$ electrons with $N/2$ electrons of each
spin defines a feasible point, so that it suffices to construct a trial state.

\subsection{The trial state}
Let $d(k)=\abs{\abs k^2-1}/2$. Let $r$ denote dyadic numbers $2^{-j}$. Let $\chi_r\ge0$ be smooth radial functions of $q$, obtained from one function by scaling, that are supported in $r/2\le\abs q\le2r$ and whose sum over $y\le r\le u_0$ is at most one
everywhere and equal to one for $2y\le\abs q\le u_0/2$. Let $\varphi_r(k)=\phi(d(k)/(\delta r))$, where $0\le\phi\le1$ is smooth, $\phi(s)=0$ for $s\le1$, $\phi(s)=1$ for $2\le s\le C_0/\delta$, and $\phi(s)=0$ for $s\ge2C_0/\delta$.
Let $A=\sum_{y\le r\le u_0}A_r$ with
\begin{equation}\label{eq:trialA}
 A_r=-\frac1{2\Omega}\sum_{k,l,q,\sigma,\tau}\frac{U_q\,w_r}{\Delta}\,
 a_{k+q,\sigma}^\dagger a_{l-q,\tau}^\dagger a_{l,\tau}a_{k,\sigma},\qquad
 w_r=\chi_r(q)\varphi_r(k)\varphi_r(l)\varphi_r(k+q)\varphi_r(l-q),
\end{equation}
where $U_q=4\pi/\abs q^2$, the sum is restricted to occupied $k$, $l$ and empty $k+q$, $l-q$, and $\Delta=d(k)+d(l)+d(k+q)+d(l-q)$. On the support of $w_r$, the occupied orbitals lie inside and the empty ones outside the unit ball for small $\lambda$, because $h\ll\delta y$, and hence $d(k)+d(k+q)=k\cdot q+\abs q^2/2\le Cr$,
so that the upper cutoff in $\phi$ has no effect if $C_0$ is large. Since $h\ll\delta y$, the support avoids the orbitals near the Fermi surface whose occupation differs from that of the unit ball. All orbitals satisfy $\abs k<2$. Let
\begin{equation}
 B=A-A^\dagger,\qquad \Psi_t=e^{t\lambda B}F,\qquad 0\le t\le1 .
\end{equation}
As $B$ is bounded and skew-adjoint and conserves the number of electrons of each spin, $\Psi_t$ is normalized and admissible. We write $\mathrm{ad}_B(O)=[O,B]$. Then
$\frac{d^n}{dt^n}\ev{H}_{\Psi_t}=\lambda^n\ev{\mathrm{ad}_B^n(H)}_{\Psi_t}$.

\begin{proposition}[\pid{B1}]\label{prop:second}
Let $Q_2=\lambda^2\bigl(\frac12\ev{\mathrm{ad}_B^2(T)}_F+\ev{\mathrm{ad}_B(V)}_F\bigr)$. Then
\begin{equation}\label{eq:second}
 \frac{Q_2}{N\lambda^2}\le-\frac3{\pi^2}(F_0-C'\delta)\ln\frac1y+C ,
\end{equation}
where $C'$ is an absolute constant. Moreover, $\ev{\mathrm{ad}_B(T)}_F=0$.
\end{proposition}
\begin{proof}
For a double excitation $I=\{k,l\to p,p'\}$ of $F$, let $D$ and $X$ be the direct and the exchange matrix elements of $V$, including $\Omega^{-1}$ and the spin factors, and let $w$ and $w'$ be
the sums over $r$ of the weights $w_r$ for the two assignments of the final orbitals. Then $\ev{I\vert V\vert F}=D-X$ and $b_I=\ev{I\vert B\vert F}=-(Dw-Xw')/\Delta$, up to a common sign. Since $A^\dagger F=0$ and $TF$ is a multiple of $F$,
\begin{equation}
 \frac{Q_2}{\lambda^2}=\sum_I\bigl[\Delta b_I^2+2(D-X)b_I\bigr]
 =-\sum_I\frac{D^2(2w-w^2)+X^2(2w'-w'^2)-2DX(w+w'-ww')}\Delta .
\end{equation}
\emph{Cross terms.} We have $0\le w+w'-ww'\le w+w'$. If $w+w'>0$, all initial orbitals lie inside the unit ball and all final orbitals outside of it, because $h\ll\delta r$. Hence, the exchange transfer $q'=l-q-k$ satisfies $\Delta=-q\cdot q'$. If $w\ne0$, then $\Delta\ge c\delta\abs q$, and hence $\abs{q'}\ge c\delta$ and $X\le C/\Omega$. At fixed $q$ with $\abs q\approx r$, there are at most $C\Omega r$ choices of each of $k$ and $l$. The part with $w$ is therefore at most
$C\Omega^{-2}\sum_rr^{-2}\,\Omega r^3(\Omega r)^2r^{-1}\le C\Omega$. The part with $w'$ is equal to it by relabeling.

\emph{Direct terms.} We add the excitations with coinciding initial orbitals (coinciding final orbitals would give $\Delta=-\abs q^2<0$ and do not occur), for which $D=X$, $w=w'$, and the total numerator vanishes; their cross terms are included in the preceding bound. The sum over unordered excitations is converted into a sum over $q$ and pairs as in \cref{lem:vacpairs}, and $2w-w^2\ge0$ is bounded from below by one where $w=1$ and by zero elsewhere. Thus, the direct terms contribute at most
\begin{equation}\label{eq:directlower}
 -\frac1{2\Omega^2}\sum_{2y\le\abs q\le u_0/2}U_q^2\sum\nolimits^{(\delta)}\frac1\Delta ,
\end{equation}
where the inner sum runs over pairs in $\mathrm{ph}(q)\times\mathrm{ph}(-q)$ with $d\ge4\delta\abs q$ for all four orbitals. For these, $\varphi_r=1$ at every scale $r\le2\abs q$ that contributes.

Let $\abs q=u$, and let $n_q^\delta(s)$ be the number of such pairs in $\mathrm{ph}(q)$ with $ut\le s$. If the cube around a point lies in the region defined by the conditions on the pair, its center is counted. The cross sections and the interval of $t$ change by at most $Ch$ if all conditions are strengthened by $Ch$, so that $\Omega^{-1}n_q^\delta(s)\ge\nu_u^\delta(s)-Ch$, where
$\nu_u^\delta$ is defined as $\nu_u$ with the area $2\pi uf_u^\delta(t)$ of the restricted cross section. At fixed $t\le1-u/2$, the variable $d(k)$ is distributed uniformly on $[0,ut]$ with density $2\pi$, and $d(k)+d(k+q)=ut$. Hence, $f_u^\delta(t)=(t-8\delta)_+$ there. Both counting functions vanish for $s<8\delta u$, and they are constant for $s\ge Cu$. By the argument of \cref{lem:vaclattice}, with errors bounded by
$Chu\int_{8\delta u}^\infty\!\int_{8\delta u}^\infty(s+s')^{-3}ds\,ds'\le Ch$,
\begin{equation}
 \frac1{\Omega^2}\sum\nolimits^{(\delta)}\frac1\Delta\ge\frac u{4\pi^4}\iint_{[0,1-u/2]^2}\frac{(t-8\delta)_+(t'-8\delta)_+}{t+t'}\,dt\,dt'-Ch
 \ge\frac u{4\pi^4}(F_0-C'\delta-C'u)-Ch .
\end{equation}
The sum over $q$ is compared with $\int\abs q^{-3}dq$ as in \cref{prop:vacuum}, now from below, with an error $C(1+h/y)$.
\end{proof}

\subsection{Terms of fixed order}
\begin{proposition}[\pid{B2}]\label{prop:orders}
Let $\ell_y=1+\ln(1/y)$. For $n\ge2$,
\begin{equation}
 \abs{\ev{\mathrm{ad}_B^n(T)}_F}\le C_nN\ell_y\,y^{4-2n},\qquad
 \abs{\ev{\mathrm{ad}_B^n(V)}_F}\le C_nN\ell_y\,y^{2-2n} .
\end{equation}
\end{proposition}
\begin{proof}
\emph{Connected diagrams.} We use normal ordering with respect to $F$. In the product of two normally ordered even operators in either order, the terms without contraction coincide. By induction (\cref{lem:wick}), $\mathrm{ad}_B^n(O)$ is, for each choice of one monomial from every factor, a sum of at most $C_n$ terms in which every factor $B$ is contracted with a preceding
factor. Its expectation value at $F$ is a sum over the orbitals of the lines of at most $C_n$ types of connected, completely contracted diagrams. The vertices of $A$ and $A^\dagger$ have no internal contraction. Each line carries one orbital, and momentum and the number of electrons are conserved at every vertex.

The operator $T$ contributes only through $[T,B]=A^{(1)}+(A^{(1)})^\dagger$, where $A^{(1)}=[T,A]$ has the additional factor $\Delta$. Moreover, $V=\mathrm{const}+\sum_ke_kn_k+V_4$ with a normally ordered $V_4$ and $e_k=-\Omega^{-1}\sum4\pi/\abs{k-p}^2$, where $n_k=a_k^\dagger a_k$, the label $k$ includes the spin, and the sum runs over the occupied $p\ne k$ of the same spin. Indeed, the contraction in the product $\rho_q^\dagger\rho_q$ cancels $M_q$ exactly, also in the finite basis, and normal ordering of the remaining quartic operator with respect to $F$ gives two equal exchange terms and a constant. We have $\abs{e_k}\le C$ by \cref{lem:sums} for $\abs{k-p}\le1$ and by $N/\Omega=1/(3\pi^2)$ for $\abs{k-p}>1$. Hence, the one-body part also yields a vertex of the form
of $A$, with a bounded additional factor. Lines outside $\abs k<2$ do not occur.

\emph{Scales.} A vertex $A_r$ has a coefficient of modulus at most $C/(\Omega r^3)$, and all its lines satisfy $\delta r\le d\le Cr$. Hence, the scales of two vertices of this type that share a line are comparable. If a set of at most $n$ such vertices is connected by lines among themselves and the largest scale is given, there are at most $C_n$ choices of the other dyadic scales. The number of orbitals at scale $r$ is at most $C\Omega r$.

\emph{Free lines.} In a connected diagram, the momenta of the lines outside a spanning tree determine the others. All vertices have even degree, so that no line is a bridge: otherwise, the sum of the degrees of one component would be odd. Consider the two lines at one vertex that belong to the same factor
$\rho_q$, $q\ne0$. If their removal disconnects the diagram, conservation for the component that does not contain the vertex shows that they carry the same momentum, which contradicts $q\ne0$. Therefore, there is a spanning tree that contains neither of them.

\emph{The operator $T$ and the one-body part.} There are $n$ vertices and $2n$ lines, and hence $n+1$ free lines. All scales are comparable to one scale $r$. Choose the two lines of one transfer $q$, $\abs q\le2r$, as free lines. They admit at most $C\Omega r\cdot\Omega r^3$ choices, and the others $(C\Omega r)^{n-1}$. The sum is at most
$C_n\Omega\,r^{-3n}r^4r^{n-1}=C_n\Omega r^{3-2n}$ for the one-body part and, because of the factor $\Delta\le Cr$, $C_n\Omega r^{4-2n}$ for $T$. Summation over $r\ge y$ gives at most $C_n\Omega\ell_yy^{4-2n}$ for $T$, and the one-body part is smaller than claimed.

\emph{The quartic part.} There are $n+1$ vertices and $n+2$ free lines. Let $k$ and $p=k+q$ be the lines of one factor $\rho_q$ of $V_4$. In a component of the diagram without the vertex $V_4$, the sum of the degrees is twice the number of the internal lines plus the number of the lines that join the component to $V_4$. The latter number is therefore even and positive, so that there are one or two components.
If there is one, all scales are comparable to one $r$. With $k$ and $p$ free, and
\begin{equation}\label{eq:surface}
 \frac1{\Omega^2}\sum_{\substack{k\ne p\\ d(k)\approx r,\,d(p)\approx s}}\frac1{\abs{k-p}^2}\le C\,rs\,\ell_y ,
\end{equation}
the sum is at most $C_n\Omega r^{-3n}r^nr^2\ell_y$. If there are two, each is joined to $V_4$ by two lines, one entering and one leaving. The lines $k$ and $p$ belong to different components, because otherwise they would carry the same momentum. Let the components have $n_1$ and $n_2$ vertices and the scales $r$ and $s$. Each contains $2n_i-1$ internal lines. Spanning trees of the two components, together with the lines that join them to $V_4$ and are different from $k$ and $p$, form a spanning tree of the diagram, so that $(2n_i-1)-(n_i-1)=n_i$ internal lines of each component are free. The sum is at most
$C_n\Omega\,r^{1-2n_1}s^{1-2n_2}\ell_y$. Summation over the scales gives $C_n\Omega\ell_yy^{2-2n}$ in both cases. In \cref{eq:surface}, we compare the points with the cubes of side $h\le\min\{s,\varrho\}$ around them: at fixed $k$ there are at most $C\Omega\min\{\varrho^3,\varrho^2s\}$ points $p$ with $\abs{k-p}\approx\varrho\ge h$, and $\sum_\varrho\varrho^{-2}\min\{\varrho^3,\varrho^2s\}\le Cs\ell_y$ for the sum over the dyadic $\varrho$ between $h$ and a constant, since the terms with $\varrho\le s$ form a geometric sum and there are at most $C\ell_y$ dyadic values between $s\ge y$ and a constant.
\end{proof}

\subsection{The remainder}
The last term of the Taylor expansion is an expectation value in $\Psi_t$, where a diagrammatic expansion is not available. We use operator norms of local fields. In this subsection, the vectors $\Psi_t$ are regarded as vectors of the Fock space over all of $h\mathbb Z^3$, in which the additional orbitals are empty. The matrix elements of $T$ and of the normally ordered interaction $V$ between these vectors and their derivatives in $t$ do not change, because the vectors involve only orbitals with $\abs k<2$; they can be computed in a sufficiently large finite basis. The densities $\rho_q$ themselves do change, since they contain links to the additional orbitals. The bound may lose a fixed power of $1/y$, but not a power that grows with $m$ beyond $y^{-2m}$.

For a function $f$ of momentum, let $a_f(x)=\Omega^{-1/2}\sum_kf(k)e^{ik\cdot x}a_k$ at fixed spin. Then $\lVert a_f(x)\rVert\le(\Omega^{-1}\sum\abs f^2)^{1/2}$, and
$\{a_f(x),a_g^\dagger(x')\}=\kappa(x-x')$ with $\kappa(z)=\Omega^{-1}\sum_kf\bar g\,e^{ik\cdot z}$. We call $a_f$ and $a_f^\dagger$ fields of scale $r$ if $f$ is five times continuously differentiable, is supported in a ball of radius $Cr$ and in $\delta r\le d\le Cr$, and satisfies $\abs{\partial^\gamma f}\le Cr^{-\abs\gamma}$ for $\abs\gamma\le5$. Since $d\ge\delta r$ on the support, the restriction of $f$ to the inside or the outside of the unit ball has the same properties. On the support of the windows of the trial operator, the unit ball and the set of the occupied orbitals agree, because $h\ll\delta y$. For another field, the restrictions to the two sets differ only on orbitals that do not occur in $B$, so that the commutators with $B$ agree. For $r\ge h$, and hence for all scales of the trial operator, they have norm at most $Cr^{3/2}$.
Let $\eta$ be a smooth function with $\eta=1$ for $\abs k\le8$ and compact support. The fields $a_\eta$ and those with other fixed smooth functions of compact support are called fixed fields.

\begin{lemma}[\pid{B3.local}]\label{lem:local}
For every $j\ge1$, $\mathrm{ad}_B^j$ of a field of scale $r$ is a weighted sum and integral of products of $2j+1$ fields of scales comparable to $r$, and the sum of the moduli of the weights times the norm bounds is at most $C_jy^{-2j}r^{3/2}$. For a fixed field, the same holds with fields of scales in $[cy,1]$ and the bound $C_jy^{-2j-1/2}$.
\end{lemma}
\begin{proof}
Let $1=\sum_\alpha\psi_\alpha$ be a smooth partition of unity in momentum space by translates of one function at scale $r$. With $\Delta^{-1}=\int_0^\infty e^{-\tau\Delta}d\tau$, the amplitude in \cref{eq:trialA} factorizes, and
\begin{equation}\label{eq:localA}
 A_r=-\frac12\int_0^\infty\!d\tau\sum_{\alpha,\beta,\gamma,\zeta}\iint v_r(x-x')\,a_{f_\alpha}^\dagger(x)a_{f_\beta}(x)\,a_{f_\gamma}^\dagger(x')a_{f_\zeta}(x')\,dx\,dx' ,
\end{equation}
where $v_r(z)=\Omega^{-1}\sum_qU_q\chi_r(q)e^{iq\cdot z}$, $f_\alpha=\psi_\alpha\varphi_re^{-\tau d}$ is restricted to occupied or empty orbitals, and the spins are summed. Since $d\ge\delta r$ on the support, the functions $f$ are fields of scale $r$ with an additional factor $e^{-c\tau r}$. The derivatives of $e^{-\tau d}$ are bounded by means of $(\tau r)^ne^{-\tau\delta r}\le Ce^{-c\tau r}$. Furthermore, $\lVert v_r\rVert_{L^1}\le Cr^{-2}$, uniformly in $\Omega$, by \cref{lem:kernel}, which also applies to the kernels $\kappa$. Momentum conservation allows us to keep only those terms in which the patches $\alpha,\beta$ and the patches $\gamma,\zeta$ have distances at most $Cr$. There are at most $Cr^{-2}$ patches and hence $Cr^{-2}$ pairs of each kind.

The commutator of a field with a product of four fields is the sum over the four contractions. Its kernel satisfies $\lVert\kappa\rVert_{L^1}\le C$, because the product $f\bar g$ has the smoothness and the support of a function of scale $r$. For a parent field of scale $r'$, the contraction vanishes unless $r\approx r'$ and the patch is one of at most $C$ patches. The partner in the same pair then has at most $C$ choices. The cost relative to the norm bound of the parent field is at most
\begin{equation}
 C\,r^{-2}\cdot r^{-1}\cdot r^{-2}\cdot r^{9/2}\,r^{-3/2}=Cr^{-2} ,
\end{equation}
where the factors are due to the number of remaining pairs of patches, the integral over $\tau$, the norm of $v_r$, the three new fields, and the parent field. For a fixed field, the contracted patch has $Cr^{-2}$ choices, and the cost is $Cr^{-2}r^{-2}r^{-1}r^{-2}r^{9/2}=Cr^{-5/2}$. The commutator with a product of fields is given by the Leibniz rule, since $B$ is even. Induction and summation over $r\ge y$ prove the claim. If the initial scale is smaller than $h$, the norm bound of the initial field is not needed: a nonzero contraction requires an overlap with a window of the trial operator, whose scale is then comparable, and the norm of the contracted field cancels in the cost.
\end{proof}

\begin{proposition}[\pid{B3}]\label{prop:remT}
For $m\ge2$ and $0\le t\le1$, $\abs{\ev{\mathrm{ad}_B^m(T)}_{\Psi_t}}\le C_mNy^{-2m-1}$.
\end{proposition}
\begin{proof}
In $\mathrm{ad}_B$, $T$ may be replaced by $\sum_\sigma\int a_g^\dagger(x)a_\eta(x)\,dx$ with $g=\frac12\abs k^2\eta$, because the difference commutes with $B$. The Leibniz rule and \cref{lem:local} bound the norm of the local density by $C_my^{-2m-1}$. Integration over the volume $\Omega$ gives the claim.
\end{proof}

\begin{proposition}[\pid{B4}]\label{prop:remV}
For $m\ge2$ and $0\le t\le1$, $\abs{\ev{\mathrm{ad}_B^m(V)}_{\Psi_t}}\le C_mNy^{-2m-8}$.
\end{proposition}
\begin{proof}
All states $\Psi_t$ and their derivatives are supported on orbitals with $\abs k<2$. On such states, the expectation value of $V$ does not change if the basis is completed to all of $h\mathbb Z^3$, and only $\abs q\le4$ contributes. With the full density $\rho_q$,
\begin{equation}
 \ev V_{\Psi_t}=\frac1{2\Omega}\sum_{0<\abs q\le4}U_q\bigl(\lVert\rho_q\Psi_t\rVert^2-N\bigr) .
\end{equation}
Let $M_j(t)=\Omega^{-1}\bigl(\sum_{0<\abs q\le4}\abs q^{-2}\lVert\mathrm{ad}_B^j(\rho_q)\Psi_t\rVert^2\bigr)^{1/2}$. The formula for $\ev V_{\Psi_t}$ holds for all real $t$. Its $m$th derivative, divided by $\lambda^m$, expresses $\ev{\mathrm{ad}_B^m(V)}_{\Psi_t}$ by commutators of $\rho_q^\dagger\rho_q$, and the term with $N$ drops out. Since $B^\dagger=-B$, $\mathrm{ad}_B^j(\rho_q^\dagger)=\mathrm{ad}_B^j(\rho_q)^\dagger$, and the Cauchy--Schwarz inequality gives
\begin{equation}\label{eq:MM}
 \abs{\ev{\mathrm{ad}_B^m(V)}_{\Psi_t}}\le2\pi\Omega\sum_{j=0}^m\binom mjM_j(t)M_{m-j}(t) .
\end{equation}

\emph{Exact extraction of a factor $q$.} Let $j\ge1$. We write $a_f(x)=\int\check f(-w)a_\eta(x+w)\,dw$ in \cref{eq:localA}, where $w$ runs over $\mathbb R^3$, $\check f$ is the Fourier kernel of the smooth function $f$ as defined in \cref{lem:kernel}, and $a_\eta$ is extended periodically. The weight for $a_f^\dagger$ is the complex conjugate. For the full density, with the sign convention $\rho_q=\int e^{iq\cdot x}\sum_\sigma a^\dagger(x)a(x)\,dx$, $[\rho_q,a^\dagger(x)]=e^{iq\cdot x}a^\dagger(x)$ and $[\rho_q,a(x)]=-e^{iq\cdot x}a(x)$. The commutator of $\rho_q$ with the pair $a_\eta^\dagger(x+w)a_\eta(x+w')$, integrated with these weights, multiplies the integrand by
\begin{equation}
 e^{iq\cdot(x+w)}-e^{iq\cdot(x+w')}=iq\cdot(w-w')\int_0^1e^{iq\cdot(x+\xi)}ds,\qquad\xi=w'+s(w-w') .
\end{equation}
This is an exact identity after the integration over $w$ and $w'$, because $\eta=1$ on the supports of the functions $f$ and on their translates by $\abs q\le4$; it is not an identity for the commutator of $\rho_q$ with $a_\eta(x)$ at a point.
A translation of the integration variable $x$ by $\xi$ at fixed $w$, $w'$, and $s$ yields
\begin{equation}
 [\rho_q,B]=\sum_{c=1}^3q_c\int e^{iq\cdot x}O_c(x)\,dx ,
\end{equation}
where $O_c$ does not depend on $q$ and is a weighted sum and integral of products of two fixed fields and two fields of scale $r\ge y$ with translated arguments. Since $\int(1+\abs w)\abs{\check f(w)}\,dw\le Cr^{-1}$ by \cref{lem:kernel}, the sum of the weights times the norm bounds is at most $C\sum_rr^{-4}r^{-1}r^{-2}r^{-1}r^3\le Cy^{-5}$. By \cref{lem:local}, the norm of
$\mathrm{ad}_B^{j-1}(O_c(x))$ is at most $C_jy^{-2(j-1)-6}=C_jy^{-2j-4}$.

The functions $\Omega^{-1/2}e^{iq\cdot x}$ are orthonormal. By the Bessel inequality for functions with values in the Hilbert space and $\abs{q_c}\le\abs q$,
\begin{equation}
 M_j(t)^2\le\frac C{\Omega^2}\sum_{c,q}\Bigl\lVert\int e^{iq\cdot x}\,\mathrm{ad}_B^{j-1}(O_c(x))\Psi_t\,dx\Bigr\rVert^2
 \le\frac C\Omega\sum_c\int\lVert\mathrm{ad}_B^{j-1}(O_c(x))\Psi_t\rVert^2dx\le C_jy^{-4j-8} .
\end{equation}
For $j=0$, $\lVert\rho_qF\rVert^2\le N$ for $q\ne0$, \cref{lem:sums}, and $\Omega=3\pi^2N$ give $M_0(0)\le C$. Integration of the derivative of $e^{-t\lambda B}\rho_qe^{t\lambda B}F$ gives $M_0(t)\le M_0(0)+\lambda\int_0^tM_1(s)\,ds\le C+C\lambda y^{-6}\le Cy^{-4}$. Insertion into \cref{eq:MM} proves the claim.
\end{proof}

\begin{theorem}[\pid{B}]\label{thm:upper}
For every $\kappa>0$, there are $\lambda_\kappa>0$ and $C_\kappa$ with the following property. If $0<\lambda\le\lambda_\kappa$, $\Lambda\ge3$, and $h\le\lambda$, then there is a normalized state $\Psi$ of $N$ electrons, $N/2$ of each spin, in the basis $\abs k\le\Lambda$ with
\begin{equation}
 \frac{\ev H_\Psi-\ev H_F}{N\lambda^2}\le(a-\kappa)\ln r_s+C_\kappa .
\end{equation}
\end{theorem}
\begin{proof}
The numbers $\varepsilon$ and $\delta$ are fixed first, as functions of $\kappa$ (see below). Then we choose an integer $m\ge3$ with $2\varepsilon m>5$. Taylor's formula for $t\mapsto\ev{T+\lambda V}_{\Psi_t}$ with $\Psi=\Psi_1$ gives
\begin{equation}
\begin{aligned}
 \frac{\ev H_\Psi-\ev H_F}{N\lambda^2}\le{}&\frac{Q_2}{N\lambda^2}
 +C\ell_y\sum_{n=3}^{m-1}\lambda^{n-2}y^{4-2n}+C\ell_y\sum_{n=2}^{m-1}\lambda^{n-1}y^{2-2n}\\
 &+C\lambda^{m-2}y^{-2m-1}+C\lambda^{m-1}y^{-2m-8} .
\end{aligned}
\end{equation}
The two sums are at most $C\ell_y\theta$. The last two terms are at most $C\theta^m(\lambda^{-5/2}+\lambda^{-5})$, because $y\ge\lambda^{1/2}$. All of them vanish as $\lambda\to0$. By \cref{prop:second} and $3F_0/\pi^2=2a$, the right side is at most
\begin{equation}
 -\Bigl(2a-\frac{3C'\delta}{\pi^2}\Bigr)\Bigl(\frac12-\varepsilon\Bigr)\ln\frac1\lambda+C .
\end{equation}
Choose $\varepsilon$ and $\delta$ so small that the coefficient is at least $a-\kappa$, and use $\lambda=r_s/\alpha$.
\end{proof}

\section{Leading coefficient}\label{sec:leading}
\begin{proof}[Proof of \cref{thm:one}]
At fixed $r_s$, the condition $h\le\lambda$ holds for all large $N$. \Cref{thm:lower,thm:upper} give
$a\ln r_s-C\le L\le U\le(a-\kappa)\ln r_s+C_\kappa$ for small $r_s$, and both bounds also hold for $e^{\mathrm{ex}}_{N,\Lambda}$. Division by $\ln r_s<0$ reverses the inequalities. Hence, the lower and upper limits of $L/\ln r_s$ and $U/\ln r_s$ as $r_s\to0$ lie between $a-\kappa$ and $a$, and $\kappa\to0$ proves the claim.
\end{proof}

The theorem concerns iterated limits. The limit $\Lambda\to\infty$ exists at fixed $N$ if $h\le\lambda$ and $\lambda$ is small (\cref{sec:thermo}), but the theorem does not assert that the limit $N\to\infty$ exists.
\section{Upper bound with a bounded error}\label{sec:remainder}
With a cutoff that is larger than $\sqrt{r_s}$, as in \cref{sec:upper}, a small fraction of the logarithm is lost. To avoid this, we take a cutoff that is proportional to $\sqrt{r_s}$. Then the parameter of the expansion of the energy is small but does not tend to zero with $r_s$, and the sum over all orders has to be bounded.
We therefore choose the scale $y=x$, where
\begin{equation}
 x=K\sqrt\lambda,\qquad \lambda/x^2=K^{-2},\qquad b_r=r/x\ge1 .
\end{equation}
In this section, $C\ge1$ and $M$ denote constants that do not depend on $n$, $K$, $N$, $\Omega$, $\Lambda$, or $\lambda$. The constant $K\ge1$ is fixed at the end, and then $\lambda$ is taken so small that $x\le c_0/16$ and that $h\le\lambda=x^2/K^2$ is smaller than $c\,c_0x$ times the relative width of the windows introduced below; this makes all orbitals of a window of one type and gives the norm bounds of the window fields. We take $C_0\ge8$, so that the upper cutoff of $\phi$ has no effect, because the support of $A_r$ lies in $d\le3r$.

\subsection{The trial state and its second-order term}
The cutoff $\delta$ now depends on the scale:
\begin{equation}
 \delta_r=c_0(x/r)^p,\qquad 0<c_0<\tfrac1{64},\quad 0<p<\tfrac12 ,
\end{equation}
where $c_0$ is fixed and $p$ is a small absolute constant with $256p\le1$, chosen in \cref{lem:scales}. The value of $p$ is determined by the exponents $e_0$ and $M$ that occur in \cref{lem:lowpart,lem:highpart}; it is very small, which is admissible because \cref{prop:secondK} holds for every $p\in(0,\frac12)$. The operators $A=\sum_{x\le r\le u_0}A_r$ and $B=\sum_rB_r$, $B_r=A_r-A_r^\dagger$, and the state $\Psi_t$ are defined as in \cref{eq:trialA} with $y=x$ and with $\delta_r$ in place of $\delta$.
To specify the cutoff uniformly in $\delta$, let $\zeta$ be a fixed smooth nondecreasing function that vanishes on $(-\infty,0]$ and equals one on $[1,\infty)$. We use $\phi_\delta(t)=\zeta(t-1)\zeta(2C_0/\delta-t)$ and $\varphi_r(k)=\phi_{\delta_r}(d(k)/(\delta_r r))$. The first five derivatives of $\phi_\delta$ are bounded uniformly in $\delta$.
Since $\delta_rr\ge c_0x\gg h$, the operators are well defined and act on orbitals with $\abs k<2$.

\begin{proposition}[\pid{C1}]\label{prop:secondK}
With $Q_2$ as in \cref{prop:second}, $Q_2/(N\lambda^2)\le-2a\ln(1/x)+C$.
\end{proposition}
\begin{proof}
We follow the proof of \cref{prop:second}. \emph{Direct terms.} At $\abs q=u$, the loss in $F_0$ is at most $C(\delta_u+u)$, and the lattice error is $Ch/\delta_u$. After multiplication by $\abs q^{-4}$ and summation over $q$, the losses are at most
\begin{equation}
 C\sum_{r\ge x}(\delta_r+r)+C\sum_{r\ge x}\frac h{r\delta_r}\le C\Bigl(1+\frac hx\Bigr),
\end{equation}
because $\sum_r(x/r)^p$ and $\sum_rx(r\delta_r)^{-1}$ are bounded geometric sums.

\emph{Cross terms.} Let $s$ be the dyadic size of the largest of the four values of $d$. Then $\Delta\ge cs$, and $\Delta=-q\cdot q'$ gives $\abs{q'}\ge cs/r$ and $X\le Cr^2/(\Omega s^2)$. At fixed $q$, the condition $d(k),d(k+q)\le Cs$ restricts $k$ to a set of thickness $Cs/r$ and cross section $Cs$. Since
$s\ge c_0x\gg h$, there are at most $C\Omega s^2/r$ choices of $k$, and as many of $l$. The contribution is at most
\begin{equation}
 C\Omega^{-2}\sum_r\sum_{s\le Cr}\Omega r^3\Bigl(\frac{\Omega s^2}r\Bigr)^2\frac1{r^2}\,\frac{r^2}{s^2}\,\frac1s
 \le C\Omega\sum_r\sum_{s\le Cr}rs\le C\Omega .\qedhere
\end{equation}
\end{proof}

\subsection{Windows, balls, and ties}
We use the local fields of \cref{lem:local} with windows of width $c\delta_rr$ for a vertex of scale $r$. A \emph{window field} of scale $r$ is a field $a_f$ or $a_f^\dagger$ for which $f$ is five times continuously differentiable, is supported in one such window with $c\delta_rr\le d\le Cr$, and satisfies $\abs{\partial^\gamma f}\le C(\delta_rr)^{-\abs\gamma}$ for $\abs\gamma\le5$. The window contains only occupied or only empty orbitals. A \emph{ball field} of radius $s$ is a field whose function satisfies the same bounds with $s$ in place of $\delta_rr$ and is supported in a ball of radius $Cs$ and in $\{d\le Cs\}$.
Their norms are at most $Cr^{3/2}$ and, for $s\ge h$, $Cs^{3/2}$. The two fields at the same point of a vertex form a \emph{pair}. Every vertex $A_r$ or $A_r^\dagger$ has two pairs, each of one creator and one annihilator, one with a window of occupied and one with a window of empty orbitals, at a distance of at most $Cr$.

We write $X\lesssim Y$ if $X\le C^nY\prod_v\delta_v^{-M}$, where $n$ is the number of vertices of the term under consideration, and the product runs over these vertices $v$, with scales $r_v$ and $\delta_v=\delta_{r_v}$.

\begin{lemma}[\pid{C3}]\label{lem:step}
Consider the commutator of a product of local fields with $B$. Each contraction replaces one field by three window fields of scale $r$, where one of them forms the rest of the \emph{contracted pair}, and the two others form the \emph{free pair}. The sum over the windows of the free pair has $\lesssim r^{-2}$ terms. The total cost, including this sum, the integrals, and the change of the norm bounds, is as follows.
\begin{enumerate}
\item If the contracted field is a window field of scale $t$, then the windows overlap, the window of the contracted pair has $\lesssim1$ choices, and
\begin{equation}\label{eq:rel}
 b_r\ge c\,b_t^{1-p},\qquad b_t\ge c\,b_r^{1-p} .
\end{equation}
The cost is $\lesssim r^{-2}$.
\item If it is a ball field of radius $s$, then $\delta_rr\le Cs$, the window of the contracted pair has $\lesssim(s/r)^2$ choices, and the cost is $\lesssim r^{-5/2}s^{1/2}$.
\end{enumerate}
The number of terms in $\mathrm{ad}_B^j$ of a product of at most four fields is at most $C^jj!$, not counting the choices of windows and scales.
\end{lemma}
\begin{proof}
As in \cref{lem:local}, the integral over $\tau$ costs $\lesssim r^{-1}$, because the normalized derivatives of $e^{-\tau d}$ in a window are at most $Ce^{-c\tau\delta_rr}$. The norm of $v_r$ in $L^1$ is at most $Cr^{-2}$, and the kernel of the contraction, whose function is smooth at the smaller of the two widths, has $L^1$ norm at most $C$. Both hold on the torus by \cref{lem:kernel}.
A shell $\{d\le Cr\}$ contains $\lesssim r^{-2}$ windows, and $\lesssim(s/r)^2$ of them meet a ball of radius $Cs$. If windows of scales $r$ and $t$ overlap, the values of $d$ give $\delta_tt\le Cr$ and $\delta_rr\le Ct$, which is \cref{eq:rel}. In particular, $(r/t)^{3/2}\lesssim1$. The costs are therefore
\begin{equation}
 r^{-2}\cdot r^{-1}\cdot r^{-2}\cdot r^{9/2}\,t^{-3/2}\lesssim r^{-2}
 \qquad\text{and}\qquad
 \Bigl(\frac sr\Bigr)^2r^{-2}\cdot r^{-1}\cdot r^{-2}\cdot r^{9/2}\,s^{-3/2}=r^{-5/2}s^{1/2} .
\end{equation}
$\mathrm{ad}_B^i$ of the product has at most $4+2i$ fields, and each contracts with at most four fields of one of finitely many types. Finally, $\prod_{i<j}(4+2i)\le C^jj!$.
\end{proof}

No part of the factor $n!$ is available for a sum over complete contractions. Instead, we use a conservation law for single orbitals, applied a bounded number of times.

\begin{lemma}[\pid{C4}]\label{lem:tie}
Let $P$ be a product of fields with definite windows. If $\ev P_F\ne0$, then the window of every creator in $P$ meets that of an annihilator, and conversely. Moreover, $\ev P_F$ does not change if a field $g$ is restricted to the window of a field $f$ of the opposite type, provided that $f$ meets no other field of the opposite type.
\end{lemma}
\begin{proof}
$F$ is an eigenvector of every $n_k=a_k^\dagger a_k$. In the expansion of $P$ in orbitals, only terms with equally many creators and annihilators of each orbital have a nonzero expectation value.
\end{proof}

The lemma holds for functions with arbitrary supports, in particular for functions that are restricted to a window or to the complement of a window. A ball field whose function has been restricted only to complements of windows is still called a ball field. Such restrictions are made only after all commutators have been expanded and estimated. Afterwards, only the support and the norm of a field are used, and no derivative of a restricted function is estimated. The norm of a field that is restricted to a window of scale $r$ is at most $Cr^{3/2}$, and a restriction to a complement does not increase the bound of the norm.

A \emph{class} consists of pairs connected by contractions of type (1) in \cref{lem:step}. A \emph{cluster} consists of vertices connected by these contractions; below, the two roots of a squared norm, which have the same scale, are also regarded as connected. The scales in a cluster satisfy \cref{eq:rel} along a connected graph. Each class starts with one pair whose first window we may sum over the entire shell. Given that window, the second window and all subsequent pairs in that class have $\lesssim 1$ choices in total. Indeed, the partners of a pair are within $Cr_v$ of each other, and each new pair in the class overlaps a previously chosen window. Each field is contracted at most once, so the powers of $\delta_v^{-1}$ used at any one vertex are bounded independently of the order.

For the first pair created by a contraction of type (2) we retain its support condition but bound its number of positions by the number in the entire shell. Thus, for a ball of radius $S$ and an incoming vertex of scale $r'$, where $S\le4$ in every application, we use
\begin{equation}\label{eq:gain}
 \#\{\text{positions}\}\lesssim (r')^{-2},\qquad
 \text{cost}\lesssim (r')^{-5/2}S^{-3/2}.
\end{equation}
This replaces $(S/r')^2$ by $(r')^{-2}$ in the count of \cref{lem:step}(2). Consequently, the initial bounds for the window counts are independent across classes.

Consider a class containing just one pair. For the pairs counted below, at least one field survives, since another contraction at that pair would have added a second pair to the class. Each surviving field must overlap a field of the opposite type by \cref{lem:tie}. For an ordinary pair the partner must belong to another pair, since the two windows of the original pair are disjoint. The density pairs introduced below are treated separately. We call the use of such an overlap a \emph{tie}. For a tie to another window, fixing the latter leaves $\lesssim 1$ choices for the single pair at vertex $v$, giving a gain of $r_v^2$. This follows from the overlap count in \cref{lem:step}(1). We merge the classes. When the two vertices belong to different clusters we also merge the clusters, since \cref{eq:rel} holds across the overlap. Ties to ball fields are described below.

The ties are selected one after the other. After a single pair has been tied to a field of a class, the merged class has at least two pairs, and a class that has been removed from the count is not selected again. Hence, every initial class is selected at most once, and a class that serves as the partner of a tie is not selected at a later step. The positions are counted in the following order. First, we count all windows of the initial classes that are never selected, beginning with the first window of each class and proceeding along the contractions of type (1), and the positions of the density pairs in the low part below. Then we count the selected single pairs in the order in which they were selected. The partner of a selected pair belongs to a class that is never selected or to one that was selected at an earlier step, so that its position is already fixed. No circular dependence occurs. For each sequence of ties we impose the selected overlaps in counting the positions. We may ignore any extra conditions used to select that sequence once we have bounded the contribution of each allowed term. At each tie, there are at most $Cn$ choices of the pair and at most $Cn$ choices of its partner. Since the number of ties is bounded, these choices cost at most a factor $C^n$. We take norms of the remaining fields only after selecting the ties.

\begin{lemma}[\pid{C6}]\label{lem:scales}
Let $e_0$ and $M$ be given. There are $p>0$ and $C$ with the following property. Let $G$ be a cluster with $m$ vertices, and let $\abs{e_v}\le e_0$ be numbers with $e_v\le-2$ for all but at most $e_0$ vertices and $\sum_ve_v\le-\frac14$. Then, for every connected graph along which \cref{eq:rel} holds,
\begin{equation}
 \sum_{(r_v)}\prod_{v\in G}b_{r_v}^{e_v}\,\delta_v^{-M}\le C^m .
\end{equation}
More precisely, every term is at most $C^m\prod_vb_{r_v}^{-\eta}$, where $\eta>0$ depends only on $e_0$ and $M$, and $C$ depends also on $c_0$ and on the constant $c$ in \cref{eq:rel}.
\end{lemma}
\begin{proof}
Let $D$ be a large number that depends on $e_0$, and let $\beta=\max_vb_{r_v}$. If $m\le D$, then all $b_{r_v}$ lie between $c_D\beta^{(1-p)^D}$ and $\beta$. Hence, the product of the powers $b^{e_v}$ is at most $C\beta^{-1/8}\le C\prod_vb_{r_v}^{-1/(8D)}$ for small $p$.
If $m>D$, there is a connected set of $D$ vertices that contains a vertex with $b_{r_v}=\beta$, and $b\ge c_D\beta^{(1-p)^D}$ on it. At least $D-e_0$ of its vertices have $e_v\le-2$, and the factor $b^{-1}$ of each of them compensates for the at most $e_0$ exceptional factors, including an additional $b^{-1}$ for these. A factor $b_{r_v}^{-1}$ remains at every vertex. In both cases,
$\delta_v^{-M}=c_0^{-M}b_{r_v}^{pM}$ is absorbed if $pM\le1/(16D)$. Thus, every term is at most $C^m\prod_vb_{r_v}^{-1/(16D)}$, which is the second claim with $\eta=1/(16D)$, and the geometric sums over the $r_v$ converge.
\end{proof}

\subsection{The kinetic energy}
\begin{proposition}[\pid{C.T}]\label{prop:allT}
For $n\ge3$, $\abs{\ev{\mathrm{ad}_B^n(T)}_F}\le C^nn!\,Nx^{4-2n}$.
\end{proposition}
\begin{proof}
$[T,A_r]$ is obtained from $A_r$ by removal of the factor $\Delta^{-1}$, up to the sign. There is no integral over $\tau$, and the cost of this root vertex is $\lesssim r^{-4}\cdot r^{-2}\cdot r^6=1$ per unit volume. The other $n-1$ vertices cost $\lesssim r_v^{-2}$ each by \cref{lem:step}, and all of them belong to one cluster. There are $2n$ pairs. The root has two classes, and every other vertex adds one, so that there are $n+1$ classes. Hence,
some class is a single pair, and one tie gains $r_v^2$ for its vertex $v$. The total power of $x$ is $-2(n-1)+2=4-2n$, and the exponents of the $b_{r_v}$ have the same sum, which is at most $-2$. \Cref{lem:scales} and the integral over the volume $\Omega$ prove the claim.
\end{proof}

\subsection{The Coulomb energy}
For operator families $Y=(Y_q)$ and weights $0\le\theta(q)\le1$, define the seminorm
\begin{equation}
 \lVert Y\rVert_\theta=\frac1\Omega\Bigl(\sum_{0<\abs q\le4}\theta(q)\abs q^{-2}\lVert Y_qF\rVert^2\Bigr)^{1/2} .
\end{equation}
Let $\rho=(\rho_q)$ be the densities of a basis with a fixed cutoff $\Lambda'\ge\max\{\Lambda,6\}$. All orbitals that occur in $B$ satisfy $\abs k<2$, so that, for $\abs q\le4$, the orbitals that occur in $\mathrm{ad}_B^j(\rho_q)F$ and are not occupied in $F$ satisfy $\abs k<6$, and the inner products of these vectors and the norms of the commutators with the roots below do not depend on $\Lambda'$. The operator $\mathrm{ad}_B^n(V)$ of the given basis can differ from that of the larger basis, because the subtracted term $M_q$ need not commute with $B$ if $k+q$ lies outside the basis for some $k$ touched by $B$. Its expectation value at $F$, however, is $\lambda^{-n}$ times the $n$th derivative of $\ev V_{\Psi_t}$ at $t=0$, and $\ev V_{\Psi_t}$ is the same in both bases, because $\Psi_t$ involves only orbitals with $\abs k<2$ and all other orbitals are empty. As in \cref{prop:remV}, at $t=0$ and for $n\ge1$,
\begin{equation}\label{eq:Vn}
 \ev{\mathrm{ad}_B^n(V)}_F=\sum_{j=0}^n\binom nj\frac{2\pi}\Omega\sum_{0<\abs q\le4}\abs q^{-2}\ev{\mathrm{ad}_B^j(\rho_q)^\dagger\,\mathrm{ad}_B^{n-j}(\rho_q)}_F .
\end{equation}
For $j\ge1$, write $Y_{j,r_0}(q)=\mathrm{ad}_B^{j-1}([\rho_q,B_{r_0}])$, so that $\mathrm{ad}_B^j(\rho_q)=\sum_{r_0}Y_{j,r_0}(q)$. For each \emph{root scale} $r_0$, let $\theta^{\mathrm{lo}}_{r_0}$ be the indicator of the \emph{low} part $0<\abs q\le\min\{4,C_1r_0\}$ and $\theta^{\mathrm{hi}}_s$ the indicator of the \emph{high} part $s<\abs q\le\min\{2s,4\}$. Here $C_1$ is a large absolute constant and each sum over $s$ runs over $s=2^kC_1r_0<4$ with $k\ge0$. On a given part we write $\theta$ for its indicator.

The integrals over positions in this subsection can also be read as sums over a sufficiently fine periodic grid, normalized by the volume of its cells. All momenta that occur are bounded, so that the Fourier identities remain exact, and the bounds are uniform in the grid. Translations by displacements that are not grid points, which occur in the low part, are then not permutations of the grid. They are replaced by an interpolation that is exact for the transfers $\abs q\le4$; on a sufficiently fine grid, the sum of the moduli of its weights is bounded by an absolute constant.

\begin{lemma}[\pid{C.root}]\label{lem:root}
On each part, $[\rho_q,B_{r_0}]$ is a sum of a bounded number of terms $\omega(q)\int e^{iq\cdot z}O(z)\,dz$, where $O$ does not depend on $q$ and $\abs{\omega(q)}\le\abs q$. Moreover, $O(z)$ is a weighted sum and integral of products of one pair of window fields of scale $r_0$ and one \emph{density pair}. Per unit volume:
\begin{enumerate}
\item In the low part, the density pair consists of two ball fields of radius $r_0$, and the cost of $O$ is $\lesssim r_0^{-2}$.
\item In a high part, it consists of a window field $\alpha$ of scale $r_0$ and a ball field $\sigma$ of radius $s$ whose function vanishes on the window of $\alpha$, and the cost is $\lesssim r_0^{-5/2}s^{1/2}$.
\end{enumerate}
In both cases, the cost includes the sums over $\lesssim r_0^{-4}$ positions of the two pairs. For every $j\ge1$,
\begin{equation}\label{eq:bessel}
 \lVert\mathrm{ad}_B^{j-1}([\rho,B_{r_0}])\rVert_\theta^2\le\frac C\Omega\sum_O\int\lVert\mathrm{ad}_B^{j-1}(O(z))F\rVert^2dz .
\end{equation}
\end{lemma}
\begin{proof}
After integration against the kernels of the windows, the commutator with $\rho_q$ multiplies a field $a^\dagger(z)$ or $a(z)$ by $\pm e^{iq\cdot z}$, because the supports of the windows and their translates by $\abs q\le4$ lie inside the basis with the cutoff $\Lambda'$; for the fields $a(z)$ of the finite basis themselves, the commutator contains in addition a projection onto the allowed momenta. For the low part, we use the identity with $w-w'$ in the proof of \cref{prop:remV}. The smooth function $\eta$ there may be replaced by one that is supported in a ball of radius $Cr_0$ and equal to one near the window, because the momenta change by at most $C_1r_0$. The factor $\abs{w-w'}$ costs $\lesssim r_0^{-1}$. The cost is
$r_0^{-4}\cdot r_0^{-1}\cdot r_0^{-2}\cdot r_0^6\cdot r_0^{-1}=r_0^{-2}$.

For the high part, we write $1=s\cdot s^{-1}$. Since $s<\abs q$, we may take $\omega(q)=s$, and the factor $s^{-1}$ belongs to $O$, which therefore does not depend on $q$. The commutator of $\rho_q$ with one field $a_f$ is $\int\check f(-w)e^{iq\cdot(z+w)}a(z+w)\,dw$ up to the sign. Its momenta lie at distances between $cs$ and $Cs$ from the window of the other field $\alpha$ of the pair, if $C_1$ is large, so that $a$ may be replaced by a ball field $\sigma$ of this kind that does not depend on $q$. The cost is
$r_0^{-4}\cdot r_0^{-1}\cdot r_0^{-2}\cdot r_0^{9/2}s^{3/2}\cdot s^{-1}=r_0^{-5/2}s^{1/2}$.

In both cases, a translation of $z$ removes the shifts from the exponential. \Cref{eq:bessel} follows from the Bessel inequality for the orthonormal functions $\Omega^{-1/2}e^{iq\cdot z}$.
\end{proof}

We expand the right side of \cref{eq:bessel} as the expectation value of a product of two copies, an adjoint and an original, each with $j$ vertices and with the same root scale $r_0$, the same $s$, and the same type of $O$. The roots of both copies have the same scale and belong to one cluster $G_0$. Each contraction of type (2) in \cref{lem:step} starts a new cluster. Let $G_1,\dots,G_\nu$ be these clusters, and let $m_i$ be the number of vertices of $G_i$, $0\le i\le\nu$, so that $\sum_im_i=2j$. The \emph{excess} of a cluster is the number of counted classes minus half the number of counted pairs. For $i\ge1$, $G_i$ has $2m_i$ pairs and $m_i+1$ classes, giving excess one. In the low part, the density pairs are omitted from these counts. The sums over their positions are contained in the cost of the roots in \cref{lem:root} and are carried out separately, so that the centers of the two balls are fixed before any window of a counted class.

A cluster of positive excess has a counted class with a single pair. Tying it to a counted class merges the two classes. Tying it to an uncounted class removes it from the class count while retaining its pair in the pair count. In either case the total excess decreases by one. If clusters merge, their new excess is the sum of their previous excesses minus one. A tie to an unrestricted ball field in the low part removes a class without merging clusters. We continue until all excesses vanish. Thus the number of ties within any final cluster is the sum of the initial excesses of its constituents. There are at most five ties in the low part and at most four in a high part.

Apart from the sums over scales and windows and the integrals over positions, the expansion of the squared norm has at most $(C^jj!)^2$ terms, including the choices of the ties and the decompositions of the ball fields. Only the roots, the first vertices of the additional clusters, the vertices involved in ties, and the vertices carrying an endpoint weight can have exponents other than $-2$. Their number and the absolute values of their exponents are bounded independently of $j$. We choose $p$ once by \cref{lem:scales}, small enough also to satisfy $256p\le1$. That lemma leaves a factor $b_{r_0}^{-\eta}$ at fixed $r_0$ and an additional $b_R^{-\eta}$ when both copies have a prescribed maximum scale $R$. Indeed, there are two occurrences of the root scale even if $R=r_0$, and the choice of vertices at the maximum costs at most $(2j)^2$. We sum the remaining scales and terms before taking the square root. The resulting bounds contain $C^j j!$ and are summable over $r_0$ and, where applicable, $R$. We sum over $s$ separately.

\begin{lemma}[\pid{C.low}]\label{lem:lowpart}
For the low part, the sums over root scales satisfy
\begin{equation}\label{eq:lowY}
 \begin{aligned}
 \sum_{r_0}\lVert Y_{j,r_0}\rVert_{\theta^{\mathrm{lo}}_{r_0}} &\le C^j j!\,x^{1-2j} && (j\ge1),\\
 \sum_{r_0}r_0\lVert Y_{j,r_0}\rVert_{\theta^{\mathrm{lo}}_{r_0}} &\le C^j j!\,x^{2-2j} && (j\ge2).
 \end{aligned}
\end{equation}
\end{lemma}
\begin{proof}
Each root starts one counted class with one pair. Every further vertex in $G_0$ adds one class and two pairs. Thus the two roots give $G_0$ a total of $2m_0-2$ counted pairs and $m_0$ classes, hence excess one. A tie to a window gains $r_v^2$. If the chosen field meets only ball fields of the opposite type, split the first such ball field into its restrictions to the window and its complement. In the second term proceed to the next ball field. By \cref{lem:tie}, the term in which all the ball fields avoid the window vanishes. Each of the at most four remaining terms has a ball field restricted to the window. Given the ball center, there are $\lesssim (r_0/r_v)^2$ possible positions by \cref{lem:step}(2). The restricted field has norm at most $Cr_v^{3/2}$, giving the gain
\begin{equation}\label{eq:balltie}
 r_v^2(r_0/r_v)^2(r_v/r_0)^{3/2}=r_v^{3/2}r_0^{1/2}.
\end{equation}
The restricted field belongs to the class of the chosen window, which is now excluded from the class count. A later tie to this field is a tie to a window of scale $r_v$ and not a second tie to a ball. Overlap with the original ball implies $\delta_vr_v\le Cr_0$ and need not imply \cref{eq:rel} between $r_v$ and $r_0$.

Let $D_0$ be the set of the two roots, and let $v_i$ be the first vertex of $G_i$ for $i\ge1$. By \cref{lem:root,eq:gain}, the costs before ties satisfy
\begin{equation}
 \begin{aligned}
 \mathrm{cost}(G_0)&\lesssim r_0^{-4}\prod_{v\in G_0\setminus D_0}r_v^{-2},\\
 \mathrm{cost}(G_i)&\lesssim r_{v_i}^{-5/2}r_0^{-3/2}\prod_{v\in G_i\setminus\{v_i\}}r_v^{-2}\qquad(i\ge1).
 \end{aligned}
\end{equation}
Put $b_0=r_0/x$. Writing $r_v=xb_{r_v}$, each of the $1+\nu$ ties contributes $x^2$ by the window gain or \cref{eq:balltie}. The overall power of $x$ is $-4j-2\nu+2(1+\nu)=2-4j$.

Consider a final cluster without roots made up of $l$ initial clusters with $m$ vertices in total. Of its $l$ ties, let $d$ be to ball fields. The sum of the exponents of the $b_{r_v}$ within the cluster is $-2m+3l/2-d/2\le-l/2$. The additional factor $b_0^{-3l/2+d/2}\le b_0^{-l}$ is assigned to the roots. Suppose that $\mu$ initial clusters have merged with $G_0$. The resulting cluster has $M_0\ge m_0+\mu$ vertices and accounts for $1+\mu$ ties. All factors $b_0^{-3/2}$ and all factors $b_0^{1/2}$ from ties to balls are assigned to the roots. The factors $b_0^{1/2}$ from the ties within the cluster of the roots compensate the smaller gains $b_{r_v}^{3/2}$ there. If $d'\le\nu-\mu$ denotes the number of ties to balls in the other final clusters, the sum of the exponents in the cluster of the roots is
\begin{equation}
 -2M_0-\frac\mu2+2(1+\mu)-\frac{3\nu}2+\frac{d'}2=2-2M_0-\frac32(\nu-\mu)+\frac{d'}2\le2-2m_0-2\mu-(\nu-\mu).
\end{equation} For the weighted bound, $r_0^2$ adds two to this sum and two to the overall power of $x$. For $m_0\ge3$ the sum remains at most $-2$. If $m_0=2$ and $j\ge2$, both copies have a contraction of type (2), so that $\nu\ge2$, and the same bound holds. Only a bounded number of exponents differ from $-2$. Applying \cref{lem:scales} to each final cluster, taking the square root, and summing over $r_0$ proves \cref{eq:lowY}.
\end{proof}

In the high part at scale $s$, let $Y^0_{j,r_0,s,R}$ denote the part in which $\sigma$ survives and the largest vertex scale is $R$, and let $Y^1_{j,r_0,s}$ denote the part in which $\sigma$ is contracted. These families are obtained by sorting the terms in $\mathrm{ad}_B^{j-1}(O)$ before taking the Fourier coefficient in \cref{lem:root}.

\begin{lemma}[\pid{C.high}]\label{lem:highpart}
For $j\ge1$, the sum of the seminorms of all high parts satisfies
\[
 \sum_{r_0,s,R}\lVert Y^0_{j,r_0,s,R}\rVert_{\theta^{\mathrm{hi}}_s}
 +\sum_{r_0,s}\lVert Y^1_{j,r_0,s}\rVert_{\theta^{\mathrm{hi}}_s}
 \le C^j j!\,x^{1-2j}.
\]
For $j\ge2$, we also have
\begin{equation}
 \begin{aligned}
 \sum_{r_0,s,R}(sR)^{1/2}\lVert Y^0_{j,r_0,s,R}\rVert_{\theta^{\mathrm{hi}}_s}&\le C^j j!\,x^{2-2j},\\
 \sum_{r_0,s}s\lVert Y^1_{j,r_0,s}\rVert_{\theta^{\mathrm{hi}}_s}&\le C^j j!\,x^{2-2j}.
 \end{aligned}
\end{equation}
\end{lemma}
\begin{proof}
Now every field $\alpha$ is counted as one pair, whether or not $\sigma$ is contracted. Then $G_0$ has $2m_0$ pairs and $m_0+2$ classes, and its excess is two. The squared cost of the roots is $r_0^{-5}s$.

\emph{No contraction of $\sigma$.} We first separate the terms in which $\sigma$ is a creator from those in which it is an annihilator, which changes the bound by a constant factor. There is only the cluster $G_0$, $m_0=2j$. The two $\sigma$ fields have the same type before taking the adjoint of one copy. Therefore, the field $\alpha$ of one copy has the same type as $\sigma$ of the other copy, and it does not meet $\sigma$ of its own copy. If $\alpha$ is a single pair, it is tied to a window field. Any other single pair has two surviving fields of opposite types. Either one of them is tied to a window field, with the gain $r_v^2$, or one of them meets only $\sigma$ of
the first copy and the other only $\sigma$ of the second copy. In the latter case, the window has $\lesssim(s/r_v)^2$ choices relative to the field $\alpha$ of the first copy, whose position is fixed before, and both ball fields can be restricted to windows of scale $r_v$. The gain is
\begin{equation}
 r_v^2\,(s/r_v)^2\,(r_v/s)^3=r_v^2\,(r_v/s) .
\end{equation}
This occurs at most once, since both ball fields are then restricted to the windows of the chosen pair. This is counted as one tie to the class of this $\alpha$, and the two classes merge. In the count of the positions, only the overlap with $\sigma$ of the first copy is used; the center of this ball is determined by $\alpha$ of the same copy, by \cref{lem:root}. The overlap with the ball of the second copy is dropped. Hence, the field $\alpha$ of the second copy need not be fixed before and may be selected later. All vertices already belong to $G_0$, so we need no further scale relation across this tie. Since $\delta_vr_v\le Cs$, the factor $r_v/s$ is bounded by $C/\delta_v$ and is absorbed in $\lesssim$. With two ties, the power of $x$ and the sum of the exponents are both $-5-2(2j-2)+4=3-4j\le-1$. With the additional factor $sR\le s\,x\max_vb_{r_v}$, they are $4-4j\le-4$ for $j\ge2$. In all cases, a positive power of $s$ remains, so that the sum over $s$ converges.

\emph{Contraction of $\sigma$.}
Both copies now have a contraction of type (2), so that $\nu=2$, and every tie is to a window. The roots cost $\lesssim r_0^{-5}s$. For $i=1,2$, let $v_i$ be the first vertex of $G_i$. Then \cref{eq:gain} gives the initial bound
\begin{equation}
 \mathrm{cost}(G_i)\lesssim r_{v_i}^{-5/2}s^{-3/2}\prod_{v\in G_i\setminus\{v_i\}}r_v^{-2}.
\end{equation}
The other vertices of $G_0$ cost $\lesssim r_v^{-2}$ each. The initial excesses are $2,1,1$, so four ties give a factor $x^8$ and the overall powers are $x^{6-4j}s^{-2}$. In a final cluster without roots made up of $l$ initial clusters with $m$ vertices in total, the sum of the exponents of the $b_{r_v}$ is $-2m+3l/2\le-l/2$. In the root cluster it is $3-2m_0+\sum_{i\in I}(3/2-2m_i)\le-1$, where $I$ indexes the clusters merged with $G_0$. Applying \cref{lem:scales} and taking the square root at fixed $s$ gives the factor $x^{3-2j}s^{-1}$ in addition to $C^j j!$ and the summable root factor. For the unweighted bound, the dyadic sum of $s^{-1}$ is at most $C/r_0\le C/x$. With weight $s$ the sum costs at most $C\ln(1/x)$. Since $x^{3-2j}\ln(1/x)\le Cx^{2-2j}$, this proves the weighted estimate as well.
\end{proof}

\begin{proposition}[\pid{C.V}]\label{prop:allV}
For $n\ge2$, $\abs{\ev{\mathrm{ad}_B^n(V)}_F}\le C^nn!\,Nx^{2-2n}$.
\end{proposition}
\begin{proof}
For $1\le j\le n-1$, the Cauchy--Schwarz inequality and the first bounds of \cref{lem:lowpart,lem:highpart} show that the term $j$ in \cref{eq:Vn} is at most $C\Omega\binom nj\,C^nj!\,(n-j)!\,x^{2-2n}$.

Let $j=0$; the case $j=n$ is its complex conjugate. The vector $\rho_qF$ is a sum of the orthogonal vectors $a_{k+q}^\dagger a_kF$ with $k$ occupied and $k+q$ empty. We split $\mathrm{ad}_B^n(\rho_q)$ as above. Let $\Pi$ be a projection onto the span of some of these vectors, and
\begin{equation}
 m_\theta(\Pi)^2=\frac1{\Omega^2}\sum_{0<\abs q\le4}\theta(q)\abs q^{-2}\lVert\Pi\rho_qF\rVert^2 .
\end{equation}
The number of pairs $(k,k+q)$ is at most $C\Omega(\abs q+h)$ at fixed $q$. Hence, $m_\theta(1)\le Cr_0$ in the low part and $m_\theta(1)\le Cs$ in a high part. In the terms with superscript $0$, all fields except for one have windows. By \cref{lem:tie}, the inner product with $a_{k+q}^\dagger a_kF$ vanishes unless $k$ or $k+q$ lies in one of them, and then $\min\{d(k),d(k+q)\}\le CR$. There are at most $C\Omega R\cdot\Omega s^3$ such pairs with
$\abs q\approx s$, so that the corresponding projection satisfies $m_\theta(\Pi)\le C(sR)^{1/2}$. The Cauchy--Schwarz inequality and the bounds of \cref{lem:lowpart,lem:highpart} with these weights give $C^nn!\,\Omega x^{2-2n}$. The sum over $j$ has $n+1$ terms, and $\binom njj!\,(n-j)!=n!$.
\end{proof}

\subsection{The bounded remainder}
\begin{theorem}[\pid{C}]\label{thm:upperK}
There are $\lambda_1>0$ and $C$ with the following property. If $0<\lambda\le\lambda_1$, $\Lambda\ge3$, and $N$ is a closed-shell number with $h\le\lambda$, then there is a normalized state $\Psi$ of $N$ electrons, $N/2$ of each spin, in the basis $\abs k\le\Lambda$ with
\begin{equation}
 \frac{\ev H_\Psi-\ev H_F}{N\lambda^2}\le a\ln r_s+C .
\end{equation}
\end{theorem}
\begin{proof}
In the finite-dimensional space of the given box, the exponential series converges. With $\Psi=\Psi_1$ and $\lambda=K^{-2}x^2$, \cref{prop:allT,prop:allV} give
\begin{equation}
\begin{aligned}
 \frac{\abs{\ev H_\Psi-\ev H_F-Q_2}}{N\lambda^2}
 &\le\sum_{n\ge3}\frac{\lambda^{n-2}}{n!}\frac{\abs{\ev{\mathrm{ad}_B^n(T)}_F}}N+\sum_{n\ge2}\frac{\lambda^{n-1}}{n!}\frac{\abs{\ev{\mathrm{ad}_B^n(V)}_F}}N\\
 &\le\sum_{n\ge3}C^nK^{-2(n-2)}+\sum_{n\ge2}C^nK^{-2(n-1)}=\frac{C^3+C^2}{K^2-C}
\end{aligned}
\end{equation}
for $K^2>C$. Since $C$ does not depend on $K$, we may fix such a $K$. The claim follows from \cref{prop:secondK}, $2a\ln x=a\ln\lambda+2a\ln K$, and $\lambda=r_s/\alpha$.
\end{proof}

\begin{proof}[Proof of \cref{thm:two}]
Combine \cref{thm:lower,thm:upperK} with $e_{N,\Lambda}\le e^{\mathrm{ex}}_{N,\Lambda}$.
\end{proof}
\section{The thermodynamic limit}\label{sec:thermo}
\Cref{thm:two} is uniform in $N$ and $\Lambda$, but it does not imply that $e_{N,\Lambda}$ converges as $\Lambda\to\infty$ or $N\to\infty$. This section describes why both limits exist at every fixed $r_s$ (\cref{thm:three}). The limit $\Lambda\to\infty$ is taken first.

\subsection{Complete basis}
Let $N$ be a closed-shell number with $h\le\lambda$. For the exact energy, every state of $N$ electrons in the basis with the cutoff $\Lambda$ is a state in the basis with a larger cutoff, with the same expectation value of $H$. Indeed, the quadratic terms of $\rho_q^\dagger\rho_q$ and $M_q$ cancel, so that $\rho_q^\dagger\rho_q-M_q$ is a sum of products $a^\dagger a^\dagger aa$ of orbitals of the basis, and every additional product for the larger basis contains a new orbital and vanishes in the state. Hence, $e^{\mathrm{ex}}_{N,\Lambda}$ does not increase with $\Lambda$. For the relaxation, a feasible point is not given by a state, but it can be extended to a larger basis by the value zero for all normally ordered products that contain a new orbital: \cref{lem:mono} of the \SM{} shows that the extension satisfies all conditions of \cref{def:feasible} and has the same energy. Hence, $e_{N,\Lambda}$ does not increase with $\Lambda$ either. At fixed $r_s$, $e_{N,\Lambda}$ is bounded from below (\cref{lem:yukawa}), and so is $e^{\mathrm{ex}}_{N,\Lambda}\ge e_{N,\Lambda}$. Therefore, both limits exist, and the lower and upper limits in $\Lambda$ in the definitions of $L(r_s)$ and $U(r_s)$ are limits.

\subsection{Large systems}
Proofs for the exact energy compare boxes of different size by means of products of states and of the restriction of states to subsystems. For the relaxation, both steps need a substitute. The restriction of a feasible point to a subsystem need not have a definite number of electrons, and then the contraction conditions in \cref{def:feasible} fail, which are also needed for the consequences of $\Ttp$ in \cref{prop:shift}. If such restrictions are multiplied, the total number of electrons is not definite either. The long range of the Coulomb interaction is an additional difficulty. The proof in \cref{app:thermo} has four steps.

\emph{Cells.} A smooth window selects a cube in the periodic box. The restriction of a feasible point to this cell is a linear functional $\omega$ on the operators of degree at most four of finitely many local orbitals. It satisfies P, Q, G for operators with an added constant, and the inequality $\omega((A+D)^\dagger(A+D)+(A+E)(A+E)^\dagger)\ge0$ of \cref{prop:shift} with two independent one-index operators $D$ and $E$. Only the mean numbers of electrons $\omega(N_\sigma)$ are prescribed (\cref{lem:cut}).

\emph{Gluing.} From $m$ copies of $\omega$, we construct a feasible point with exactly $N/2$ electrons of each spin. For the cells and the numbers $m$ considered in \cref{prop:cell}, a small change of $\omega$ first adjusts the mean numbers of electrons to $\omega(N_\sigma)=N/(2m)$ and makes the inequalities for the one-electron density matrix, for P and Q, and for the covariances strict. Then we keep the moments within every cell and assign the value zero to the monomials that change the number of electrons of one spin in one cell. In the product of the copies, the total numbers of electrons still fluctuate. These fluctuations are removed by a correction of order $1/m$ between different cells. For operators $X_i$ and $Y_j$ of degree two in the cells $i\ne j$, let
\begin{equation}\label{eq:gluemain}
 \ev{X_iY_j}=\omega(X)\omega(Y)-\frac1{m-1}\sum_{\sigma,\tau}(\mathsf K^{-1})_{\sigma\tau}\,u_\sigma(X)\,u_\tau(Y),
\end{equation}
where $u_\sigma(X)=\omega(XN_\sigma)-\omega(X)\omega(N_\sigma)$ is the covariance with the number of electrons in the cell, and $\mathsf K_{\sigma\tau}=u_\sigma(N_\tau)$. With this choice, the corrections from the $m-1$ other cells cancel the covariance within a cell exactly, so that both conditions of \cref{eq:spincond} hold. The other conditions hold for all sufficiently large $m$ (\cref{lem:glue}). A strict inequality is not needed for $\Ttp$: the loss caused by the correction is of the same order as the terms that must compensate it, and the two constants agree. As a result, the energy per electron of every such cell, scaled to the given density, which consists of its kinetic energy, its Hartree energy with periodic repetition, and the Coulomb energy of its correlations, is an upper bound to the energies per electron of all sufficiently large boxes in the limit of a complete basis, up to an arbitrarily small error (\cref{prop:cell}).

\emph{Choice of the cells.} The cells are cut out of a feasible point of a large box that nearly minimizes the energy with the screened interaction $4\pi/(\abs q^2+\mu^2)$. Their side is $\ell=1/\mu$, up to a smooth boundary layer whose width is of order $\mu^{1/3}$. The density of such a cell is almost constant, so that its Hartree energy is small. The interaction of its correlations is the Coulomb interaction multiplied by the overlap function of the window. After an average over the orientations of the cell, the Fourier transform of this product differs from the screened interaction, multiplied by the value of the overlap function at zero distance, by a quantity that is bounded by differences of screened interactions (\cref{lem:windowkernel}). The value at zero distance tends to one as $\mu\to0$. Since $\ev{\rho_q^\dagger\rho_q}\ge0$ by the $G$ condition, the error is bounded by the corresponding differences of energies. Let $f_\mu(N)$ be the infimum of the energy per electron, in units of $k_F^2$, over all cutoffs and all feasible points for the interaction with the screening parameter $\mu$. For large $N'$, the energy $\Phi_\mu$ per electron of the feasible point in the box with $N'$ electrons then satisfies
\begin{equation}
 \limsup_{N\to\infty}f_0(N)\le\Phi_\mu+C\,(\Phi_\mu-\Phi_{2\mu})+C_\lambda\,\mu^{2/3},
\end{equation}
where $\Phi_{2\mu}$ is the energy of the same feasible point for the parameter $2\mu$, $C$ is an absolute constant, and $C_\lambda$ depends only on $\lambda$ (\cref{prop:compare}). The difference $\Phi_\mu-\Phi_{2\mu}$ can be negative. Therefore, its coefficient $C$ is kept fixed in the following, whereas $C_\lambda$ may be increased.

\emph{Removal of the screening.} Up to an error of order $\mu$, $f_\mu(N)$ does not increase with $\mu$. In particular, $f_\mu(N)\le f_0(N)+C\lambda\mu$. Hence, the lower limits $x_n$ of $f_\mu(N)$ as $N\to\infty$ for $\mu=2^{-n}$ converge as $n\to\infty$ to a number $x_*$ that is not larger than the lower limit of $f_0(N)$, and $x_n-x_{n-1}\to0$. There are arbitrarily large boxes in which $f_\mu$ is close to $x_n$, and in every sufficiently large box, $f_{2\mu}$ is not much smaller than $x_{n-1}$. For a suitable box with $N'$ electrons, $\Phi_\mu-\Phi_{2\mu}$ is therefore at most $x_n-x_{n-1}$ up to an arbitrarily small error. It follows that the upper limit of $f_0(N)$ is at most $x_*$ and hence not larger than its lower limit. The energy of the Fermi sea per electron converges, and this proves \cref{thm:three}.

The comparison of Coulomb systems of different size by averages over cells, in particular with Yukawa potentials and with averages over orientations, is well established~\cite{ConlonLiebYau1988,GrafSchenker1995,HainzlLewinSolovej2009}, and \cref{lem:cut} corresponds to the localization of states in Fock space that is described in \refcite{HainzlLewinSolovej2009}. The gluing by \cref{eq:gluemain} is adapted to the relaxation: it yields a feasible point, and whether this point is given by a state is neither needed nor decided.

\section{Discussion and conclusions}\label{sec:conclusions}
We have shown that the variational 2-RDM method with the $P$, $Q$, $G$, and $\Ttp$ conditions yields the leading term $a\ln r_s$ of the correlation energy of the uniform electron gas at high density, with an error per electron that is bounded uniformly in the size of the system and of the basis. By \cref{thm:two},
\begin{equation}
 0\le e^{\mathrm{ex}}_{N,\Lambda}-e_{N,\Lambda}\le 2C,\qquad
 \frac{e_{N,\Lambda}}{e^{\mathrm{ex}}_{N,\Lambda}}=1+O\Bigl(\frac1{\abs{\ln r_s}}\Bigr),
\end{equation}
where the second estimate uses $\abs{e^{\mathrm{ex}}_{N,\Lambda}}\ge a\abs{\ln r_s}/2$ for small $r_s$. The relative error of the correlation energy therefore vanishes as $r_s\to0$ within the range $Nr_s^3\ge6\pi^2$. In this range and for $\Lambda\ge3$, no order of the limits is required for the leading coefficient: along every family of closed shells and cutoffs with $r_s\to0$, both energies divided by $\ln r_s$ tend to $a$. At every fixed density, the energy per electron of the relaxation has a limit $e_\infty(r_s)$ for a complete basis and an infinite system (\cref{thm:three}), and $e_\infty(r_s)=a\ln r_s+O(1)$ as $r_s\to0$.

\subsection{Implications for the method}
The number of variables and constraints of the method grows only polynomially with the size of the basis. The result shows that such a relaxation, with a fixed set of conditions, can reproduce the leading term of the correlation energy of a metallic system in a regime in which finite-order perturbation theory diverges. No diagrams are summed in the proof of the lower bound. The $G$ condition, which states that $\ev{\rho_q^\dagger\rho_q}$ is nonnegative, is the key to the estimate for small transfers. Together with the geometry of the Fermi sea, it gives a bound that is consistent with the screening scale $\sqrt{r_s}$. The $\Ttp$ condition leads to the coefficient $a$. This division of tasks corresponds to the physical picture of screening and second-order correlation. We have not attempted to optimize the constants in the estimates.

The bound on the error per electron is uniform in $N$. This does not contradict the lack of size extensivity found in calculations with $P$, $Q$, and $G$~\cite{NakataYasuda2009}. Size extensivity concerns the exact additivity of the energy for noninteracting copies, and a bounded error per electron is compatible with an error that is not strictly proportional to the size of the system. Moreover, the conditions considered here are different.

The lower bound uses $P$, $Q$, $G$, $0\le\gamma\le I$, the particle-number conditions, and $\Ttp$ with repeated indices and one-index operators. We do not know whether the coefficient $a$ is also obtained without $\Ttp$, or with $T_2$ in its place. For finite systems, $P$, $Q$, and $G$ do not suffice for the second-order energy in
general~\cite{Hastings2022,Nakata2026}, and $T_2$ can fail at second order in an example~\cite{Nakata2026}, which suggests, but does not prove, that the coefficient changes. The logarithmic coefficient does distinguish between methods in the case of functionals of the one-electron density matrix: for the M\"uller functional, a larger
coefficient has been obtained, and for the Cs\'anyi--Arias corrected Hartree--Fock functional, there is no logarithm~\cite{Siedentop2026}.

\subsection{Limitations and open problems}
\Cref{thm:two,thm:one} are asymptotic. The constants are not computed, and neither the range of $r_s$ nor the size of the error at metallic densities follows from them. \Cref{thm:three} holds at every density, but it gives neither the value of the limit nor the rate of convergence. Only closed shells in a cubic periodic box are considered, in three dimensions and without spin polarization.

We determine the constant term neither for the relaxation nor for the exact energy. For the exact energy in the thermodynamic limit, its value is stated in \refcite{ChenMaZhao2026}. Our proofs do not show that $e_\infty(r_s)-a\ln r_s$ has a limit as $r_s\to0$, and they leave open whether the constants of the relaxation and of the exact energy agree. If both exist for the same order of limits, that of the relaxation is not larger, because $e_{N,\Lambda}\le e^{\mathrm{ex}}_{N,\Lambda}$. For the constant term, the contributions at $\abs q\approx\sqrt{r_s}$ must be computed instead of being bounded. In the expansion of Gell-Mann and Brueckner, the constant $b$ of \cref{eq:gb} consists of contributions of the ring diagrams of all
orders and of the second-order exchange energy~\cite{GellMannBrueckner1957}. The proofs given here do not decide whether the conditions determine the former.

The other main open problem is the coefficient for weaker sets of conditions.

\subsection{Formal verification}\label{sec:formal}
Proofs of this length are difficult to check by reading alone. We have therefore formalized the results in the proof assistant Lean~\cite{Lean4} (version~4) with its library Mathlib~\cite{Mathlib}. The formalization contains the lower bound, \cref{thm:lower}, the two upper bounds, \cref{thm:upper,thm:upperK}, and \cref{thm:two,thm:one,thm:three}, including the facts about the model on which they rest, the existence of the Fermi sea as a feasible point, the spin conditions, and the existence of the closed-shell boxes. The formal statements use no hypotheses beyond the model. The statements on the trial state are formalized for one explicit choice of the smooth cutoffs, which suffices for the theorems. Some formal proofs differ from those given here; in particular, the contracted part of \cref{lem:highpart} is proved by a different selection of ties. \Cref{app:lean} of the \SM{} lists the formal counterparts of the statements and the differences.

The formal proofs have been checked by the Lean kernel. Whether the formal statements express the statements of this paper is not decided by the kernel. This agreement and the proofs given here have been checked by AI agents, but not yet by an independent human reader.

\section*{Supplementary Material}
The \SM{} contains the facts about states and feasible points that are used here, including the existence of the minimum and its dependence on the cutoff of the basis (\cref{app:states}); the estimates of lattice sums and smooth kernels (\cref{app:lattice}); the expansion into connected Wick contractions (\cref{app:wick}); the proof of \cref{thm:three} (\cref{app:thermo}); and the description of the Lean formalization, with tables of the formal counterparts of the theorems, propositions, and lemmas (\cref{app:lean}).\leansupplement
\section*{Author Declarations}
\subsection*{Conflict of Interest}
The author has no conflicts to disclose.

\subsection*{Use of AI Tools}
The author used Claude Code (Anthropic), an AI coding assistant, in this work: to derive and write the proofs, starting from a draft
supplied by the author; to write the Lean formalization and the exact checks; to search for and check bibliographic data; and to
draft the text of the manuscript. OpenAI's GPT-6.3 Astra model, run through the coding agent pi, wrote parts of the Lean formalization and was used
to check the proofs, the formal statements, and the text. The same model was used through ChatGPT (OpenAI) to review the manuscript and the formalization;
the method of counting the windows in \cref{sec:remainder} and the formal proof that the exact energy converges as $\Lambda\to\infty$ for every $\lambda>0$ were taken from this review.
The author has not yet checked all of the proofs in detail. The author takes full responsibility for the content of this paper.

\section*{Data Availability}
\dataavailability


\begin{thebibliography}{10}

\bibitem{Coleman1963}
A.~J. Coleman.
\newblock Structure of fermion density matrices.
\newblock {\em Rev. Mod. Phys.}, 35(3):668--686, 1963.

\bibitem{GarrodPercus1964}
Claude Garrod and Jerome~K. Percus.
\newblock Reduction of the {$N$}-particle variational problem.
\newblock {\em J. Math. Phys.}, 5:1756--1776, 1964.

\bibitem{LiuChristandlVerstraete2007}
Yi-Kai Liu, Matthias Christandl, and F.~Verstraete.
\newblock Quantum computational complexity of the {$N$}-representability
  problem: {QMA} complete.
\newblock {\em Phys. Rev. Lett.}, 98(11):110503, 2007.

\bibitem{Erdahl1978}
R.~M. Erdahl.
\newblock Representability.
\newblock {\em Int. J. Quantum Chem.}, 13(6):697--718, 1978.

\bibitem{Zhao2004}
Zhengji Zhao, Bastiaan~J. Braams, Mituhiro Fukuda, Michael~L. Overton, and
  Jerome~K. Percus.
\newblock The reduced density matrix method for electronic structure
  calculations and the role of three-index representability conditions.
\newblock {\em J. Chem. Phys.}, 120(5):2095--2104, 2004.

\bibitem{BraamsPercusZhao2007}
Bastiaan~J. Braams, Jerome~K. Percus, and Zhengji Zhao.
\newblock The {$T_1$} and {$T_2$} representability conditions.
\newblock In David~A. Mazziotti, editor, {\em Reduced-Density-Matrix Mechanics:
  With Application to Many-Electron Atoms and Molecules}, volume 134 of {\em
  Advances in Chemical Physics}, pages 93--101. Wiley, Hoboken, NJ, 2007.

\bibitem{Nakata2001}
Maho Nakata, Hiroshi Nakatsuji, Masahiro Ehara, Mitsuhiro Fukuda, Kazuhide
  Nakata, and Katsuki Fujisawa.
\newblock Variational calculations of fermion second-order reduced density
  matrices by semidefinite programming algorithm.
\newblock {\em J. Chem. Phys.}, 114(19):8282--8292, 2001.

\bibitem{Mazziotti2004}
David~A. Mazziotti.
\newblock Realization of quantum chemistry without wave functions through
  first-order semidefinite programming.
\newblock {\em Phys. Rev. Lett.}, 93(21):213001, 2004.

\bibitem{Nakata2008}
Maho Nakata, Bastiaan~J. Braams, Katsuki Fujisawa, Mituhiro Fukuda, Jerome~K.
  Percus, Makoto Yamashita, and Zhengji Zhao.
\newblock Variational calculation of second-order reduced density matrices by
  strong {$N$}-representability conditions and an accurate semidefinite
  programming solver.
\newblock {\em J. Chem. Phys.}, 128(16):164113, 2008.

\bibitem{Mazziotti2012}
David~A. Mazziotti.
\newblock Two-electron reduced density matrix as the basic variable in
  many-electron quantum chemistry and physics.
\newblock {\em Chem. Rev.}, 112(1):244--262, 2012.

\bibitem{Hastings2022}
Matthew~B. Hastings.
\newblock Perturbation theory and the sum of squares, 2022.
\newblock arXiv:2205.12325.

\bibitem{Hastings2024}
M.~B. Hastings.
\newblock Improving perturbation theory with the sum-of-squares: Third order,
  2024.
\newblock arXiv:2412.03564.

\bibitem{Nakata2026}
Maho Nakata.
\newblock Orbital sum rules for variational 2-{RDM} theory and third-order
  {M{\o}ller--Plesset} exactness of the {$T_2'$} condition, 2026.
\newblock arXiv:2612.00908.

\bibitem{NakataYasuda2009}
Maho Nakata and Koji Yasuda.
\newblock Size extensivity of the variational reduced-density-matrix method.
\newblock {\em Phys. Rev. A}, 80(4):042109, 2009.

\bibitem{Macke1950}
Wilhelm Macke.
\newblock {\"U}ber die {Wechselwirkungen} im {Fermi-Gas}.
  {Polarisationserscheinungen}, {Correlationsenergie},
  {Elektronenkondensation}.
\newblock {\em Z. Naturforsch. A}, 5(4):192--208, 1950.

\bibitem{GellMannBrueckner1957}
Murray Gell-Mann and Keith~A. Brueckner.
\newblock Correlation energy of an electron gas at high density.
\newblock {\em Phys. Rev.}, 106(2):364--368, 1957.

\bibitem{LiebNarnhofer1975}
Elliott~H. Lieb and Heide Narnhofer.
\newblock The thermodynamic limit for jellium.
\newblock {\em J. Stat. Phys.}, 12(4):291--310, 1975.
\newblock Erratum: 14, 465 (1976), doi:10.1007/BF01040705.

\bibitem{GrafSolovej1994}
Gian~Michele Graf and Jan~Philip Solovej.
\newblock A correlation estimate with applications to quantum systems with
  {Coulomb} interactions.
\newblock {\em Rev. Math. Phys.}, 6(5a):977--997, 1994.

\bibitem{HainzlPortaRexze2020}
Christian Hainzl, Marcello Porta, and Felix Rexze.
\newblock On the correlation energy of interacting fermionic systems in the
  mean-field regime.
\newblock {\em Commun. Math. Phys.}, 374(2):485--524, 2020.

\bibitem{Benedikter2021}
Niels Benedikter, Phan~Th{\`a}nh Nam, Marcello Porta, Benjamin Schlein, and
  Robert Seiringer.
\newblock Correlation energy of a weakly interacting {Fermi} gas.
\newblock {\em Invent. Math.}, 225(3):885--979, 2021.

\bibitem{ChristiansenHainzlNam2023RPA}
Martin~Ravn Christiansen, Christian Hainzl, and Phan~Th{\`a}nh Nam.
\newblock The random phase approximation for interacting {Fermi} gases in the
  mean-field regime.
\newblock {\em Forum Math. Pi}, 11:e32, 2023.

\bibitem{ChristiansenHainzlNam2023}
Martin~Ravn Christiansen, Christian Hainzl, and Phan~Th{\`a}nh Nam.
\newblock The {Gell-Mann--Brueckner} formula for the correlation energy of the
  electron gas: A rigorous upper bound in the mean-field regime.
\newblock {\em Commun. Math. Phys.}, 401:1469--1529, 2023.

\bibitem{ChristiansenHainzlNam2026}
Martin~Ravn Christiansen, Christian Hainzl, and Phan~Th{\`a}nh Nam.
\newblock The correlation energy of the electron gas in the mean-field regime.
\newblock {\em J. Amer. Math. Soc.}, 40(1):235--316, 2027.

\bibitem{BenedikterLillPortaSchlein2026}
Niels Benedikter, Sascha Lill, Marcello Porta, and Benjamin Schlein.
\newblock Upper bound on the correlation energy of a dense {Fermi} gas in the
  thermodynamic limit, 2026.
\newblock arXiv:2610.25262.

\bibitem{ChenMaZhao2026}
Yixiong Chen, Yue Ma, and Zehong Zhao.
\newblock The {Gell-Mann--Brueckner} formula through constant order for
  {Coulomb} jellium in the thermodynamic limit, 2026.
\newblock arXiv:2612.34140.

\bibitem{Lean4}
Leonardo de~Moura and Sebastian Ullrich.
\newblock The {Lean} 4 theorem prover and programming language.
\newblock In {\em Automated Deduction -- CADE 28}, Lecture Notes in Computer
  Science, pages 625--635. Springer, 2021.

\bibitem{ConlonLiebYau1988}
Joseph~G. Conlon, Elliott~H. Lieb, and Horng-Tzer Yau.
\newblock The {$N^{7/5}$} law for charged bosons.
\newblock {\em Commun. Math. Phys.}, 116(3):417--448, 1988.

\bibitem{GrafSchenker1995}
Gian~Michele Graf and Daniel Schenker.
\newblock On the molecular limit of {Coulomb} gases.
\newblock {\em Commun. Math. Phys.}, 174(1):215--227, 1995.

\bibitem{HainzlLewinSolovej2009}
Christian Hainzl, Mathieu Lewin, and Jan~Philip Solovej.
\newblock The thermodynamic limit of quantum {Coulomb} systems. {Part II}.
  {Applications}.
\newblock {\em Adv. Math.}, 221(2):488--546, 2009.

\bibitem{Siedentop2026}
Heinz Siedentop.
\newblock Two correlation scales in homogeneous density-matrix functionals: the
  {M{\"u}ller} logarithm and the sharp {Cs{\'a}nyi--Arias} asymptotics, 2026.
\newblock arXiv:2611.18018.

\bibitem{Mathlib}
{The mathlib Community}.
\newblock The {Lean} mathematical library.
\newblock In {\em Proceedings of the 9th ACM SIGPLAN International Conference
  on Certified Programs and Proofs}, pages 367--381. ACM, 2020.

\end{thebibliography}
\end{document}